\documentclass[aps,prl,reprint,superscriptaddress,balancelastpage,preprintnumbers,nofootinbib]{revtex4-2}
\usepackage{amsmath,amssymb,graphicx}
\usepackage{xcolor}
\usepackage[hidelinks]{hyperref}
\newcommand{\dd}{\mathrm d}
\DeclareSymbolFont{stmry}{U}{stmry}{m}{n}
\DeclareMathSymbol{\threestar}{\mathord}{stmry}{"04}
\newcommand{\Trp}{\mathcal T_{123}}
\newcommand{\Alt}{\mathcal A}
\newcommand{\tripcolour}{\mathbf T_{(123)}}

\begin{document}

\preprint{CERN-TH-2026-374, MITP-26-071}

\title{Three-Loop Tripole Contribution to the Massive Soft Anomalous Dimension from d'Alembertian Localization}

\author{Einan Gardi}
\affiliation{Higgs Centre for Theoretical Physics, School of Physics and Astronomy,
The University of Edinburgh, Edinburgh EH9 3FD, Scotland, UK}
\affiliation{CERN, Theoretical Physics Department, CH-1211 Geneva 23, Switzerland}
\author{Luke Lippstreu}
\affiliation{Higgs Centre for Theoretical Physics, School of Physics and Astronomy,
The University of Edinburgh, Edinburgh EH9 3FD, Scotland, UK}
\author{Andrew J. McLeod}
\affiliation{Higgs Centre for Theoretical Physics, School of Physics and Astronomy,
The University of Edinburgh, Edinburgh EH9 3FD, Scotland, UK}
\author{Laura Walsh}
\affiliation{Higgs Centre for Theoretical Physics, School of Physics and Astronomy,
The University of Edinburgh, Edinburgh EH9 3FD, Scotland, UK}
\author{Zehao Zhu}
\affiliation{Higgs Centre for Theoretical Physics, School of Physics and Astronomy,
The University of Edinburgh, Edinburgh EH9 3FD, Scotland, UK}
\affiliation{PRISMA$^{++}$ Cluster of Excellence and Institute of Physics,
Johannes Gutenberg University Mainz, 55128 Mainz, Germany}
\author{Enrico Zunino}
\affiliation{Higgs Centre for Theoretical Physics, School of Physics and Astronomy,
The University of Edinburgh, Edinburgh EH9 3FD, Scotland, UK}

\begin{abstract}
We compute the three-loop tripole contribution to the QCD soft anomalous dimension, an antisymmetric correlation between three partons, for arbitrary masses. We develop a new method for computing Wilson-line correlators, using the d'Alembertian in the line velocities to localize bulk vertices onto the Wilson lines, leading to simple differential equations. While individual diagrams mix all three cusp angles, the tripole can be written through three loops as a commutator of two single-angle dipole operators, one of which is the cusp anomalous dimension.
\end{abstract}

\maketitle

\setcounter{secnumdepth}{1}

Infrared singularities of multileg gauge-theory amplitudes factorize and exponentiate in terms of the soft anomalous dimension~\cite{Sen:1982bt,Korchemsky:1991zp,Catani:1998bh,Sterman:2002qn,Aybat:2006mz,Dixon:2009gx,Dixon:2009ur,
Gardi:2009qi,Becher:2009cu,Becher:2009qa,Becher:2009kw,Almelid:2015jia,Almelid:2017qju,Becher:2019avh,vonManteuffel:2020vjv,Liu:2022elt,Gardi:2025lws,Duhr:2025cye,Gardi:2026bootstrap,Korchemsky:1987wg,Kidonakis:2009ev,Grozin:2014hna,Grozin:2015kna,Bruser:2019yjk}, a universal quantity that correlates the colour and kinematics of the hard partons. It underlies the subtraction of singularities and the resummation of large logarithms in collider observables, e.g. for
top-quark pair production~\cite{Laenen:1993xr,Berger:1996ad,Catani:1996yz,Kidonakis:1997gm,Bonciani:1998vc,
Moch:2008qy,Czakon:2009zw,Beneke:2011mq,Cacciari:2011hy,Piclum:2018ndt,Ahrens:2010zv,Pecjak:2016nee,Czakon:2018nun,Kidonakis:2020gxo}.

While the QCD soft anomalous dimension is known at two loops
for arbitrary parton masses~\cite{Aybat:2006mz,
Ferroglia:2009ep,Ferroglia:2009ii}, complete three-loop
results for general multileg scattering are available only
for massless amplitudes~\cite{Almelid:2015jia,Almelid:2017qju}
and those with a single massive parton~\cite{Liu:2022elt,Gardi:2025lws}.
Extending these results to multiple massive partons
requires, in particular, the tripole contribution, which we
determine here for arbitrary kinematics. 
The tripole first appears at two loops~\cite{Ferroglia:2009ep,
Ferroglia:2009ii} and correlates three partons through an
antisymmetric colour tensor.
Rescaling invariance and permutation symmetry force it to vanish to all orders unless at least two of
the three partons are massive~\cite{Gardi:2009qi,Becher:2009kw}. 
While this Letter was being completed, the three-loop tripole was
computed for Maldacena--Wilson lines in $\mathcal N=4$ super
Yang--Mills (sYM) theory~\cite{Henn:2026urt,Qin:261234101}. For ordinary
Wilson lines, which we consider here in both QCD and sYM  theory, it was also obtained independently, by a
different method, in Ref.~\cite{Qin:261234121}, in full agreement with
our results. 

For an arbitrary number of massive and massless partons, the soft anomalous dimension through three loops takes the form~\cite{Ferroglia:2009ii,Gardi:2025ule,Gardi:2026bootstrap}
\begin{eqnarray}
\label{eq:soft-anomalous-dimension}
\mathbf\Gamma&=&\mathbf 1\Bigl(\sum_i\gamma_i+\sum_I\Omega_I\Bigr)
-\sum_{I<J}\mathbf T_I\cdot\mathbf T_J\,{\mathcal K}(\alpha_{IJ})\\
&+&\gamma_{\rm cusp}\Bigl(
\sum_{i<j}\mathbf T_i\cdot\mathbf T_j\log\frac{\mu^2}{-s_{ij}}+
\sum_{i,J}\mathbf T_i\cdot\mathbf T_J\log\frac{\mu\, m_J}{-s_{iJ}}
\Bigr)\nonumber\\ \nonumber
&+&\sum_{I<J<K}\mathbf T_{(IJK)}\,\mathcal T_{IJK}(\alpha_{IJ},\alpha_{IK},\alpha_{JK})
\\ \nonumber
&+&\sum_{I<J,k}\mathbf T_{(IJk)}\,\mathcal T_{IJk}(\alpha_{IJ},y_{IJk})
+\mathbf\Gamma_{\ge4}.
\end{eqnarray}
Here \(I,J,K\) label massive partons, \(i,j,k\) massless ones, and \(\mu\) is the factorization scale. All momenta are outgoing, with \(p_I^2=m_I^2\). The invariants are \(s_{IJ}=2p_I\cdot p_J+i0\), and likewise for \(s_{iJ}\) and \(s_{ij}\).

The one-parton terms \(\gamma_i\) and \(\Omega_I\) describe colour-singlet collinear singularities of massless partons~\cite{Aybat:2006mz,Gardi:2009qi,Becher:2009cu,Becher:2009qa,Moch:2005id,Moch:2005tm,Baikov:2009bg,vonManteuffel:2020vjv,Agarwal:2021zft} and soft singularities of massive partons~\cite{Korchemsky:1987wg,Korchemsky:1991zp,Kidonakis:2009ev,Grozin:2014hna,Grozin:2015kna,Bruser:2019yjk}, respectively.
Dipole terms involve pairs of colour generators 
\(
\mathbf T_I\cdot\mathbf T_J=\sum_a T_I^a T_J^a\, 
\)
while the 
tripole is defined by 
the antisymmetric 
colour tensor \(\mathbf T_{(IJK)}=if^{abc}T_I^a T_J^b T_K^c\), with \(f^{abc}\) the structure constants. 
The remainder \(\mathbf\Gamma_{\ge4}\) collects the four-generator terms, the quadrupoles, which start at three loops and correlate up to four massive or massless partons ~\cite{Gardi:2009qi,Becher:2009cu,Becher:2009qa,Becher:2009kw,Dixon:2009ur,Almelid:2015jia,Almelid:2017qju,Becher:2019avh,Liu:2022elt,Gardi:2025lws,Duhr:2025cye,Gardi:2026bootstrap}. Those correlating three massive partons were obtained in Ref.~\cite{Qin:261234121}.

Massive  dipoles are governed by 
the angle-dependent cusp anomalous dimension: for a colour-singlet pair, \(\Gamma_{\rm cusp}^{(R)}(\alpha)=C_R\,{\mathcal K}(\alpha)+2\Omega_R\), with \(C_R\) the quadratic Casimir~\cite{Polyakov:1980ca,Korchemsky:1987wg,Kidonakis:2009ev,Grozin:2014hna,Grozin:2015kna,Bruser:2019auj,Grozin:2022wse}. Dipoles involving massless partons are governed instead by the lightlike cusp \(\gamma_{\rm cusp}\)~\cite{Korchemsky:1988hd,Gardi:2009qi,Becher:2009cu,Becher:2009qa,Moch:2004pa,Henn:2019swt,vonManteuffel:2020vjv}, multiplying logarithms in which the dimensionful invariants enter together with \(\mu\), owing to collinear singularities. Unlike these dipoles, \({\mathcal K}\), \({\mathcal T}\) and \(\mathbf\Gamma_{\ge4}\) do not depend explicitly on \(\mu\). They can be computed from the ultraviolet renormalization of correlators of semi-infinite 
Wilson lines that meet at the hard interaction vertex~\cite{Polyakov:1980ca,Brandt:1981kf,Korchemsky:1985xj,Korchemsky:1987wg,Korchemsky:1991zp,Gardi:2011yz} and inherit their invariance under positive rescaling of the velocities \(\beta_I\) and~\(\beta_i\). For massive partons we define \begin{equation}
\label{eq:kinematics}
\widehat\beta_I=\frac{\beta_I}{\sqrt{\beta_I^2}}=\frac{p_I}{m_I} ,\qquad 
\widehat\beta_I\cdot\widehat\beta_J=-\frac{1}{2}\left(\alpha_{IJ} +\alpha_{IJ}^{-1}\right)
\end{equation}
where the branch of the square root is chosen such that \(|\alpha_{IJ}|\leq 1\). The tripole coefficient \(\mathcal T_{IJK}\) of three massive partons is thus a priori a general function of three variables, \(\alpha_{IJ}\), \(\alpha_{IK}\) and \(\alpha_{JK}\). If one of the partons is massless, rescaling invariance leaves only two, \(\alpha_{IJ}\) and \(y_{IJk}\equiv (m_J\,s_{kI})/(m_I\,s_{kJ})\).

Here we compute the tripole through three loops,
\begin{equation}
\mathcal T_{123}(\alpha_{12},\alpha_{13},\alpha_{23})=a^2\mathcal T_{123}^{(2)}+a^3\mathcal T_{123}^{(3)}+\mathcal O(a^4),
\end{equation}
with \(a=\alpha_s/(4\pi)\) in the \(\overline{\rm MS}\) scheme.  Remarkably, the dependence of our result on the three cusp angles is completely factorized: \(\Trp^{(3)}\) is a sum of products of just \emph{two} functions, each depending on a single \(\alpha_{IJ}\) through harmonic polylogarithms with rational prefactors.

By contrast, webs connecting several Wilson lines through bulk interactions generally couple the different angles. Even for massless partons, the quadrupole depends on algebraic functions of cross ratios involving all four lines~\cite{Almelid:2015jia,Almelid:2017qju}. For massive partons, a three-loop web connecting three lines with a single three-gluon vertex already contains polylogarithms with coupled letters, such as $1+\alpha_{12}\alpha_{13}\alpha_{23}$~\cite{Henn:2023bba}, and some integrals are not even polylogarithmic~\cite{Qin:261234101,Qin:261234121}.

Harmonic polylogarithms of individual angles are familiar from two simpler situations, both relying on non-Abelian exponentiation~\cite{Sterman:1981jc,Gatheral:1983cz,Frenkel:1984pz}. The first, the colour-singlet cusp, involves bulk vertices, but only a single angle. Exponentiation and eikonal identities reduce it through three loops to planar integrals~\cite{Grozin:2014hna,Grozin:2015kna}. The second involves several angles, but no bulk vertices. Here exponentiation organizes diagrams into \emph{webs}~\cite{Gardi:2010rn,Mitov:2010rp,Gardi:2011wa,Dukes:2013wa,Dukes:2013gea,Gardi:2013ita,Vladimirov:2015fea,Agarwal:2020nyc,Agarwal:2021him}, which combine with commutators of lower-order webs into \emph{subtracted webs}, whose simple poles enter the soft anomalous dimension~\cite{Gardi:2011yz,Gardi:2013saa}. When gluons are only exchanged directly between the Wilson lines, in multiple-gluon-exchange webs (MGEWs), subtracted webs are observed to factorize into products of single-angle polylogarithms with rational prefactors \mbox{\(r(\alpha)=(1+\alpha^2)/(1-\alpha^2)\)} and the restricted alphabet \mbox{$\{\alpha,1-\alpha^2\}$}, expressed through the moments $M_{kln}(\alpha)$~\cite{Gardi:2013saa,Falcioni:2014pka,Gardi:2021gzz} of Eq.~\eqref{eq:moments} in the Supplemental Material (SM)~\cite{SM}.

The tripole involves both several angles and bulk vertices, and until recently~\cite{Henn:2026urt,Qin:261234101,Qin:261234121} only a few such three-loop diagrams had been computed analytically~\cite{Waelkens:2017zwt,Henn:2023bba}. Going beyond the two situations above requires a way to treat bulk vertices in correlators of multiple Wilson lines. This is precisely what the d'Alembertian in the Wilson-line velocities provides, by localizing the vertices onto the lines.\footnote{%
This approach was presented in May 2026~\cite{Lippstreu:SpringAmplitudes}. A closely related one has recently been used to bootstrap the three-loop quadrupole with one massive parton~\cite{He:2026syr}.}

We first rederive the two-loop tripole in this way. At three loops, we bootstrap the webs not previously known, supplementing the d'Alembertian equations with constraints on the analytic structure of the integrals. We then show that through three loops the tripole can be written as a commutator of two dipole operators, one governed by the massive cusp anomalous dimension, and study its kinematic limits.

\section{The d'Alembertian approach}
\label{sec:two-loop-localizations}

Consider the correlator of several semi-infinite Wilson lines with velocities \(\beta_I\). Each web contributing to it involves a one-dimensional integral over each position \(x_I=s_I\beta_I\), with \(s_I\ge0\), at which a gluon is attached to a line, and a \(d\)-dimensional one over the position of each bulk vertex. The propagators depend on \(\beta_I\) only through \(x_I\), so the d'Alembertian \(\Box_{\beta_I}=\partial_{\beta_I}^{\mu}\partial_{\beta_I\mu}\) acts on those that end on line \(I\). Whenever both derivatives act on a bare propagator that connects the line to a bulk vertex, the resulting contact term localizes the vertex at the point of attachment, eliminating a \(d\)-dimensional integration. The web can thus be determined from second-order differential equations, whose source terms have fewer bulk vertices. The same property of the propagator has been used to derive differential equations for Feynman integrals, notably in \(\mathcal N=4\) sYM and its gravity dual~\cite{Drummond:2006rz,Drummond:2010cz,Dixon:2011nj,Drummond:2012bg,Drummond:2013nda,Caron-Huot:2018dsv,Arkani-Hamed:2021iya,Brown:2023mqi,Chicherin:2024hes,He:2025vqt,Dixon:2026mng,DHoker:1999mic}, and for graphical functions~\cite{Schnetz:2013hqa,Borinsky:2021gkd,Borinsky:2022lds,Schnetz:2022nsc,Schnetz:2025wtu}.

\begin{figure}[!t]
\centering
\includegraphics[width=\columnwidth]{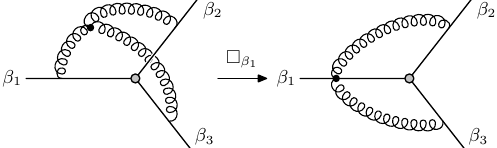}
\caption{Localization of the three-gluon vertex onto line 1 by the d'Alembertian in \(\beta_1\), Eq.~\eqref{eq:localized-w312}. The resulting line integrals are mutually independent.}
\label{fig:collapse}
\end{figure}

We demonstrate this on the only two-loop web with a bulk vertex, \(W_{\threestar}\) in Fig.~\ref{fig:collapse} (left), previously computed by several other methods~\cite{Mitov:2009sv,Mitov:2010xw,Ferroglia:2009ep,Ferroglia:2009ii,Chien:2011wz,Waelkens:2017zwt,Milloy:2020hzi,Henn:2023bba}. Three gluons, attached to the three Wilson lines at \(x_I\), meet at a cubic vertex, whose position \(z\) is integrated over \(d=4-2\epsilon\) dimensions. An exponential regulator \(e^{-im_{\rm IR}s_I\sqrt{\beta_I^2}}\) on each line removes the infrared divergences~\cite{Gardi:2011yz,Gardi:2013saa}. To extract powers of \(a\), we include a factor \(g_s^2/a=16\pi^2\) in each propagator and its inverse in each cubic vertex. The scalar part of the Feynman-gauge propagator, \(D(x)=4\pi^\epsilon\,\Gamma(1-\epsilon)\,[-x^2+i0]^{\epsilon-1}\), is a Green function of the \(d\)-dimensional d'Alembertian,
\begin{equation}
    \Box_x^{(d)}D(x-z)=-16\pi^2i\,\delta^{(d)}(x-z)\,.
\label{eq:scalar-propagator}
\end{equation}

Upon rescaling \(s_I=\tau y_I\) and \(z\to\tau z\), the integral over the common scale \(\tau\) supplies the only pole, \(1/(4\epsilon)\). The remaining integral, over \mbox{\([\dd y]=\dd y_1\dd y_2\dd y_3\,\delta(1-\sum_Iy_I)\)}, is finite, and only its value at \(d=4\) contributes to \(\mathcal T^{(2)}_{123}\). This avoids the elliptic integrals that appear at higher orders in~\(\epsilon\)~\cite{Milloy:2020hzi,Henn:2023bba}.

Each term of the cubic vertex contains the scalar product of two of the velocities. Collecting the terms accordingly, we obtain the coefficient of the pole at order \(a^2\),
\begin{equation}
W_{\threestar}^{(-1)}\!=-\frac{i}{4}\!\sum_{\mathrm{cyc}}\beta_I{\cdot}\beta_J\frac{w_{(K)(IJ)}}{\Delta_{IJ}}\!
=\frac{i}{4}\!\sum_{\mathrm{cyc}}r_{IJ}w_{(K)(IJ)},
\label{eq:Y-form-factors}
\end{equation}
where \(r_{IJ}=r(\alpha_{IJ})\) is given by
\begin{equation}
r_{IJ}=\frac{1+\alpha_{IJ}^2}{1-\alpha_{IJ}^2}=\frac{-\beta_I\cdot\beta_J}{\Delta_{IJ}}=\frac{-\beta_I\cdot\beta_J}{\sqrt{(\beta_I\cdot\beta_J)^2-\beta_I^2\beta_J^2}}\,,
\label{eq:r-Delta}
\end{equation}
with \(\Delta_{IJ}>0\) for \(\alpha_{IJ}>0\). The form factors are
\begin{equation}
\frac{w_{(K)(IJ)}}{\Delta_{IJ}}=i\!\!\int\!\!\frac{\dd^4z}{16\pi^2}[\dd y]\,\beta_K{\cdot}(\partial_{x_I}\!-\partial_{x_J})\!\prod_{L}\!D(x_L\!-z),
\label{eq:form-factor-definition}
\end{equation}
now with \(x_L=y_L\beta_L\), \(L=1,2,3\). Like \(W_{\threestar}\) itself, each form factor \(w_{(K)(IJ)}\) is invariant under rescaling of the velocities, and thus a function of the cusp variables alone. The advantage of introducing form factors is that we can apply the d'Alembertian without differentiating the prefactors \(\beta_I\cdot\beta_J\). Differentiating them would generate terms in which only one derivative acts on the propagator, without localizing the vertex. Upon acting on \(w_{(3)(12)}/\Delta_{12}\), instead, both derivatives fall on \(D(x_1-z)\), the only \(\beta_1\)-dependent factor. Since \(\Box_{\beta_1}=y_1^2\,\Box_{x_1}\), Eq.~\eqref{eq:scalar-propagator} gives
\begin{equation}
\Box_{\beta_1}\frac{w_{(3)(12)}}{\Delta_{12}}=\!\int\![\dd y]\,y_1^2\,\beta_3{\cdot}(\partial_{x_1}\!-\partial_{x_2})\!\!\prod_{L\neq1}\!\!D(x_L\!-x_1).
\label{eq:localized-w312}
\end{equation}
The vertex is now localized on line 1 (Fig.~\ref{fig:collapse}), leaving a source of the type encountered in MGEWs~\cite{Gardi:2013saa,Falcioni:2014pka,Gardi:2021gzz}. By the Cheng--Wu theorem we may set \(y_1=1\), whereupon it factorizes into one-dimensional integrals, each depending on a single angle.

Each of these integrals gives a logarithm of a cusp variable, as in the one-loop cusp anomalous dimension,
\begin{equation}
g_1(\alpha)=r(\alpha)L(\alpha)\,,\qquad L(\alpha)=2\log\alpha\,.
\label{eq:g1}
\end{equation}
Since \(1/\Delta_{12}\) is annihilated by \(\Box_{\beta_1}\), the d'Alembertian acts on \(w_{(3)(12)}\) only through first and second derivatives with respect to \(L_{IJ}=L(\alpha_{IJ})\). We therefore define the reduced d'Alembertian
\begin{align}
 \widehat\Box_{12}&\equiv-\frac{\beta_1^2}{4}\,\Delta_{12}\,\Box_{\beta_1}\frac{1}{\Delta_{12}}
 \label{eq:box-hat}\\
 &=\partial_{12}^2+\partial_{13}^2+2\xi_1\,\partial_{12}\partial_{13}
 +(r_{12}\,\xi_1-r_{13})\partial_{13}\,,\notag
\end{align}
with \(\partial_{IJ}=\partial/\partial L_{IJ}\) (see SM Sec.~\ref{sec:em-velocity-box}). The third cusp variable, \(\alpha_{23}\), enters only through
\begin{equation}
\xi_1=\frac{(\beta_1\cdot\beta_2)(\beta_1\cdot\beta_3)-\beta_1^2\,\beta_2\cdot\beta_3}{\Delta_{12}\,\Delta_{13}}\,,
\label{eq:rest-frame-angle}
\end{equation}
the cosine of the angle between lines 2 and 3 in the rest frame of line 1. Equation~\eqref{eq:localized-w312} becomes
\begin{equation}
 \widehat\Box_{12}w_{(3)(12)}=2L_{12}\!+\!4\xi_1L_{13}\!+\!2(r_{12}\xi_1\!-\!r_{13})L_{12}L_{13}.
 \label{eq:pde-w111-leg1}
\end{equation}
Every term in \(\widehat\Box_{12}\) contains derivatives, with coefficients rational in the \(\alpha_{IJ}\). This has a general consequence: acting on pure polylogarithmic functions, the reduced d'Alembertian always lowers the transcendental weight. For a function of uniform weight \(n\), it gives only terms of weights \(n-1\) and \(n-2\). Here, \(w_{(3)(12)}\), of weight three, is determined by a source of weights one and two.

The two sides of Eq.~\eqref{eq:pde-w111-leg1} match term by term if \(\partial_{13}w_{(3)(12)}=2L_{12}L_{13}\) and \(\partial_{12}^2w_{(3)(12)}=0\). Together with the antisymmetry under \(1\leftrightarrow2\), this gives
\begin{equation}
 w_{(3)(12)}=L_{12}\bigl(L_{13}^2-L_{23}^2\bigr)\,.
 \label{eq:w312-spectator-solution}
\end{equation}
The solution is unique, since the homogeneous equation admits no solutions satisfying the regularity and threshold conditions of SM Sec.~\ref{sec:em-cubic-inversion}. It agrees with numerical integration. Like the source, it is a sum of products of single-angle functions. This is not guaranteed, because the mixed derivative in \(\widehat\Box_{12}\) couples the angles, and at three loops it fails for some individual webs.

The three form factors combine into the antisymmetrized product
\begin{equation}
\Alt[u,v]\equiv\!\!\!\!\sum_{\mathrm{cyc}(I,J,K)}
\bigl[u(\alpha_{IJ})v(\alpha_{IK})-u(\alpha_{IK})v(\alpha_{IJ})\bigr]
\label{eq:alternant}
\end{equation}
of two single-angle functions \(u\) and \(v\). With the normalization of Eq.~\eqref{eq:soft-anomalous-dimension}, \(W_{\threestar}\) contributes \(\Alt[L^2,g_1]\) to \(\Trp^{(2)}\) (see SM Sec.~\ref{sec:em-cubic-normalization}). The web with two gluon exchanges, combined with the commutator of one-loop webs~\cite{Gardi:2013saa}, contributes \(\Alt[2rM_{100},g_1]\), where \(M_{100}=\operatorname{Li}_2(1-\alpha^{-2})-\operatorname{Li}_2(1-\alpha^2)\) is an MGEW function of weight two. The two-loop tripole is therefore~\cite{Ferroglia:2009ep,Ferroglia:2009ii}
\begin{equation}
    \Trp^{(2)}=\Alt[g_2,g_1]\,,\qquad g_2=L^2+2rM_{100}\,.
\label{eq:T2}
\end{equation}

The same steps apply at three loops. Since Eq.~\eqref{eq:scalar-propagator} holds in \(d\) dimensions, the form factors can be computed order by order in~\(\epsilon\), also when integrating out a subdiagram modifies the power of a propagator. For a single bulk vertex, the source again reduces to products of line integrals, each depending on a single angle. The complexity increases with the number of bulk vertices, now up to three: the source then still contains those not yet localized, and can itself be determined by a further d'Alembertian equation.

Of the 19 classes of diagrams contributing to the three-loop tripole, four were computed previously~\cite{Falcioni:2014pka,Gardi:2021gzz,Henn:2023bba}. We compute the remaining 15, web by web (see End Matter and Ref.~\cite{Gardi:TripoleCompanion}). Localization and integration by parts along the lines reduce the form factors of each web to simpler integrals, which we evaluate directly or bootstrap from their d'Alembertian equations, using an ansatz constrained by integrability and the first-entry, regularity and threshold conditions. This determines every web uniquely, and we verify each numerically at selected kinematic points.

Besides products of single-angle functions, the webs contain just two functions that couple the three angles, through the letters in Eq.~\eqref{eq:sf-alphabet}: \(g_{--}\) of Ref.~\cite{Henn:2023bba}, of weight five, and the form factors \(w^{(1)}_{(K)(IJ)}\) of \(W_{\threestar}\) with a logarithmic insertion, Eq.~\eqref{eq:w1-definition}, of weight four, determined by Eq.~\eqref{eq:w1-source}. Interestingly, the latter enter the source for the former, Eq.~\eqref{eq:g-w1-relation}. Both cancel when the webs are added up, leaving products of single-angle functions with the alphabet \(\{\alpha,1-\alpha^2\}\) of MGEWs.

\section{The tripole result}
\label{sec:tripole-result}

Summing over the subtracted webs, we obtain the three-loop tripole in QCD,
\begin{equation}
\Trp^{(3)}=c\,\Trp^{(2)}+C_A\bigl(\Alt[g_1,g_{3,1}+g_4]+\Alt[g_2,g_{3,2}]\bigr),
\label{eq:tripole}
\end{equation}
where \(c=(116C_A-40T_Fn_f)/9\), and the single-angle functions \(g_{3,1}\), \(g_{3,2}\) and \(g_4\) are given in SM Sec.~\ref{sec:em-one-cusp}, Eq.~\eqref{eq:blocks-symmetric}, and in the ancillary file~\cite{SM}. The first term has weight three, \(\Alt[g_1,g_{3,1}]\) weight four, and \(\Alt[g_1,g_4]\) and \(\Alt[g_2,g_{3,2}]\) weight five. 

The two- and three-loop results, Eqs.~\eqref{eq:T2} and~\eqref{eq:tripole}, combine into a commutator of dipoles. The sum over massive dipoles in Eq.~\eqref{eq:soft-anomalous-dimension} is \mbox{\(\mathbf K=\sum_{I<J}{\mathcal K}(\alpha_{IJ})\,\mathbf T_I\cdot\mathbf T_J\)}. We introduce a partner, \mbox{\(\mathbf P=\sum_{I<J}{\mathcal P}(\alpha_{IJ})\,\mathbf T_I\cdot\mathbf T_J\)}, with a kernel \({\mathcal P}\) to be determined. Considering the triple \(123\), we find that, through three loops,
\begin{equation}
\tripcolour\,\Trp=\tfrac12\bigl[\mathbf K,\mathbf P\bigr]=\tfrac12\,\tripcolour\,\Alt[{\mathcal K},{\mathcal P}]\,.
\label{eq:commutator}
\end{equation}
With \({\mathcal K}=\sum_{n\ge1}a^n{\mathcal K}^{(n)}\) and \({\mathcal P}=\sum_{n\ge1}a^n{\mathcal P}^{(n)}\), the coefficient of \(a^n\) in \(\Trp\) is
\begin{equation}
\Trp^{(n)}=\frac12\sum_{k=1}^{n-1}
\Alt[{\mathcal K}^{(k)},{\mathcal P}^{(n-k)}]\,,\qquad n=2,3\,,
\end{equation}
so the kernels are needed to one order less than the tripole (see SM Sec.~\ref{sec:em-one-cusp} for the explicit form).

With \({\mathcal K}\) fixed by the massive cusp anomalous dimension, matching Eq.~\eqref{eq:tripole} gives a representative for \({\mathcal P}\). In QCD we use the ${\overline{\text{MS}}}$ 
\(\kappa=(67C_A-20T_Fn_f)/9\), and the kernel coefficients are
\begin{equation}
\begin{aligned}
{\mathcal K}^{(1)}&=-2g_1,\qquad {\mathcal P}^{(1)}=g_2,\\
{\mathcal K}^{(2)}&=\kappa {\mathcal K}^{(1)}
 -2C_A\bigl[g_{3,2}-g_2-4\zeta(2)(g_1\!+\!1)-4\zeta(3)\bigr],\\
{\mathcal P}^{(2)}&=\kappa {\mathcal P}^{(1)}
 -C_A\bigl[(g_4-4\zeta(2)g_2)+g_{3,1}+2g_2\bigr].
\end{aligned}
\label{eq:dipoles}
\end{equation}
The constants in \({\mathcal K}^{(2)}\), discussed below Eq.~\eqref{OneMasslessKAsym}, drop out of \(\Trp^{(3)}\), and the terms with \(\zeta(2)g_1\) and \(\zeta(2)g_2\) cancel. The \(\kappa\) terms and the \(2g_2\) in \({\mathcal P}^{(2)}\) give \(c=2(\kappa-C_A)\) in Eq.~\eqref{eq:tripole}.

For gauge-only Wilson lines in any gauge theory with massless matter, the matter dependence in Eq.~\eqref{eq:dipoles} is entirely in \(\kappa\). For \(\mathcal N=4\) sYM theory in the \(\overline{\mathrm{DR}}\) scheme we find \mbox{\(\kappa=(67-40-24-3)\,C_A/9=0\)}, with \(-40\) from four adjoint Weyl fermions, \(-24\) from six real adjoint scalars, and \(-3\) from the conversion from \(\overline{\mathrm{MS}}\). The corresponding tripole has \(c=-2C_A\) in Eq.~\eqref{eq:tripole}, with the same weight-four and weight-five terms as in QCD. The calculation of the scalar contribution, known for the cusp~\cite{Grozin:2015kna}, will be presented in Ref.~\cite{Gardi:TripoleCompanion}. Our results agree with Ref.~\cite{Qin:261234121}. The weight-five terms also coincide with the tripole of supersymmetric Wilson lines with mutually orthogonal scalar couplings~\cite{Henn:2026urt,Qin:261234101}.

\section{Kinematic limits}
\label{sec:limits}

We now use Eq.~\eqref{eq:commutator}, established through three loops, to study two limits of the tripole. Consider first the threshold for producing partons $1$ and $2$. In the rest frame of parton $1$ we write the timelike velocities as $\beta_I=E_I(1,\mathbf{v}_I)$ with $\mathbf{v}_1=\mathbf{0}$. By Eq.~\eqref{eq:kinematics}, the relative speed of $1$ and $2$ is then \mbox{$v\equiv|\mathbf{v}_2|=(1-\alpha_{12}^2)/(1+\alpha_{12}^2)=1/r(\alpha_{12})$}. Near threshold, $v$ is small, corresponding to $\alpha_{12}\to -1$ in the physical region where partons $1$ and $2$ are both outgoing. Because $1$ and $2$ are nearly at rest relative to each other, \(\alpha_{23}=\alpha_{13}\left(1+v\cos\left(\theta\right)+\mathcal O(v^2)\right)\), with $\theta$ the angle between $\mathbf{v}_2$ and $\mathbf{v}_3$.
By Eq.~\eqref{eq:dipoles}, both dipole functions then have a Coulomb pole, which in ${\mathcal P}$ is enhanced by a logarithm,
\begin{equation}
{\mathcal K}(\alpha_{12})\simeq\frac{i\pi}{v}\,k\,,\qquad
{\mathcal P}(\alpha_{12})\simeq-\frac{2i\pi}{v}\,k\left[\log(v)+{\cal O}(1)\right],
\label{threshold_parametrization}
\end{equation}
with $k=-4a\,[1+(\kappa-4C_A)a]+{\cal O}(a^3)$. In the tripole these poles multiply differences such as ${\mathcal K}(\alpha_{23})-{\mathcal K}(\alpha_{13})$, which are of order $v$. The poles therefore cancel, and only the logarithm survives, as observed at two loops~\cite{Ferroglia:2009ii} (see SM Sec.~\ref{sec:em-threshold}),
\begin{equation}
{\cal T}_{123}\big|_{v\to 0}
=-i\pi k\,\cos(\theta)\,\log(v)\,\frac{d{\mathcal K}(\alpha_{13})}{d\log\alpha_{13}}+{\cal O}(v^0)\,.
\label{eq:threshold-logs}
\end{equation}
With partons $1,2$ outgoing and $3$ incoming the coefficient is purely imaginary. Through three loops, the tripole near threshold is thus determined by the cusp anomalous dimension alone: by its Coulomb pole and by its dependence on the angle with the third parton.
In the crossed channel, where either $1$ or $2$ is incoming, $v\to0$ corresponds to the pseudothreshold, $\alpha_{12}\to1$, where ${\cal T}_{123}$ is finite.

Another important limit is when one of the heavy partons, say parton $3$, becomes lightlike, $\beta_3^2\sim\lambda^2$, giving the tripole of two massive partons and a massless one. By Eq.~\eqref{eq:kinematics}, $\alpha_{13}$ and $\alpha_{23}$ then vanish linearly in $\lambda$, with a fixed ratio \mbox{$\alpha_{23}/\alpha_{13}=y_{123}$}, while $\alpha_{12}$ remains finite. The limit thus probes the small-$\alpha$ behaviour of ${\mathcal K}(\alpha)$ and ${\mathcal P}(\alpha)$. For the cusp anomalous dimension it is a single logarithm~\cite{Korchemsky:1987wg}, with the coefficient $\gamma_{\text{cusp}}$ of Eq.~\eqref{eq:soft-anomalous-dimension} and no constant term,
\begin{equation}
    \label{OneMasslessKAsym}
        {\mathcal K}\left(\alpha\right)\big|_{\alpha\to0}=-\gamma_{\text{cusp}}\log\left(\alpha\right)+{\cal O}\left(\alpha\right).
\end{equation}
A constant would generate colour correlations that are excluded by the factorization of amplitudes in the small-mass limit~\cite{Mitov:2006xs,Becher:2007cu}, see SM Sec.~\ref{sec:em-lightlike-source}. This fixes the constants in \({\mathcal K}^{(2)}\), Eq.~\eqref{eq:dipoles}.
A smooth one-massless limit of ${\cal T}_{123}$ requires that ${\mathcal P}(\alpha)$ is also dominated by a single logarithm,
\begin{equation}
    \label{OneMasslessP}
{\mathcal P}\left(\alpha\right)\big|_{\alpha\to0}\equiv {\mathcal P}_{\ell}\log\left(\alpha\right)+{\mathcal P}_{0}+{\cal O}\left(\alpha\right).
\end{equation}
It then follows from Eq.~\eqref{eq:commutator} that, up to ${\cal O}(\lambda)$ corrections, the limit is proportional to $\log(y_{123})$,
\begin{align}
\Trp\simeq\underbrace{-\tfrac12\bigl\{\gamma_{\text{cusp}}[{\mathcal P}(\alpha_{12})-{\mathcal P}_0]
+{\mathcal P}_\ell\,{\mathcal K}(\alpha_{12})\bigr\}}_{\textstyle{\cal R}(\alpha_{12})}\log(y_{123})\,.
\label{eq:one-lightlike}\raisetag{14pt}
\end{align}
The known ${\cal T}_{123}^{(2)}$~\cite{Ferroglia:2009ep,Gardi:2025ule} and our ${\cal T}_{123}^{(3)}$ confirm this.
Conversely, for three massive partons, eliminating ${\mathcal P}$ in favour of ${\cal R}$ in Eq.~\eqref{eq:commutator} gives
\begin{equation}
\gamma_{\text{cusp}}\,\Trp=\Alt[{\cal R},{\mathcal K}]\,,
\label{eq:reconstruction}
\end{equation}
so the tripole is determined by its one-massless limit and the cusp anomalous dimension, as also found in Refs.~\cite{Qin:261234101,Qin:261234121}.
The derivation, and ${\cal R}$ through three loops, are given in SM Sec.~\ref{sec:em-lightlike-source}.
If a second parton becomes massless, ${\cal R}(\alpha_{12})$ vanishes by Eqs.~\eqref{OneMasslessKAsym} and~\eqref{OneMasslessP}, as required by rescaling invariance and permutation symmetry.

\section{Conclusion}
\label{sec:conclusion}

We have introduced a new method for computing Wilson-line correlators, in which the d'Alembertian in the line velocities localizes bulk vertices onto the lines. Combining the resulting differential equations with analytic constraints, we have determined the three-loop tripole contribution to the soft anomalous dimension, in QCD and in \(\mathcal N=4\) sYM theory, for arbitrary parton masses. While some of the webs couple the three cusp angles, this coupling cancels in their sum, and through three loops the tripole can be written as a commutator of two dipole operators with single-angle coefficients, one of which is the massive cusp anomalous dimension. Further simplification occurs in kinematic limits: when one parton becomes massless, the dependence on its direction reduces to a single logarithm; near production threshold, the Coulomb poles cancel, leaving a single logarithm of the relative velocity.

It would be interesting to understand the origin of the commutator structure of Eq.~\eqref{eq:commutator}, and how it generalizes beyond three loops. A physical interpretation of the second dipole function ${\mathcal P}$ is suggested by the approach of Ref.~\cite{Chien:2011wz}, in which timelike Wilson lines describe static colour charges on hyperbolic space. This opens a route for a direct computation of ${\mathcal P}$, which will be pursued in a separate publication.

Our method applies more generally to correlators of Wilson lines~\cite{Gardi:DAlembertianMethod}. 
A natural next step, now underway, is the three-loop quadrupole correlating two massive and two massless partons. Together with the lightlike limit of our
result and the known multiparton
correlations~\cite{Almelid:2015jia,Liu:2022elt,Gardi:2025lws,Qin:261234121},
it would complete the three-loop soft anomalous dimension for two massive and any number of massless partons, a key ingredient in
$\mathrm{N}^3\mathrm{LL}$ resummation for top-quark pair production.
Since the method applies to any order in the dimensional regulator~\(\epsilon\), it may also extend to the finite parts of soft functions, with recent two-loop results for heavy-quark production~\cite{Wang:2018vgu,Liu:2024hfa,Liu:2025ldi} providing stringent tests.

\begin{acknowledgments}
\emph{Acknowledgments}---Following the presentation of our result by L.L.~in a seminar at CERN on 30~November 2026, we learnt from Pier Monni about an independent numerical calculation of the three-loop QCD tripole, carried out with Xiao Liu and Vitaly Magerya. We are especially grateful to them for confirming our analytic result to high precision the following day. This research has been supported by the STFC Consolidated Grant ``Particle Physics at the Higgs Centre''. A.J.M.~and L.L.~acknowledge support from the Royal Society grant URF{\textbackslash}R1{\textbackslash}221233 and from the European Research Council (ERC) under the European Union's Horizon Europe research and innovation program, grant agreement 101163627 (ERC Starting Grant ``AmpBoot''). E.G.~thanks the CERN Theoretical Physics Department for hospitality as a Scientific Associate. We acknowledge substantial contributions by AI models of OpenAI (most recently Codex with Astra~6.3) and Anthropic (most recently Claude Opus~5.6) at various stages of this work, including calculations, checks and the preparation of the manuscript. We directed their use, verified their output, and take full responsibility for the content of this paper.
\end{acknowledgments}

\bibliographystyle{apsrev4-2}
\bibliography{references}

\clearpage
\section*{End Matter}

\setlength{\dblfloatsep}{8pt plus 2pt minus 2pt}
\setlength{\dbltextfloatsep}{10pt plus 2pt minus 2pt}
\setlength{\textfloatsep}{10pt plus 2pt minus 2pt}
\predisplaypenalty=100

\begin{figure*}[!t]
\centering
\setlength{\abovecaptionskip}{3pt}\includegraphics[scale=0.88,page=1]{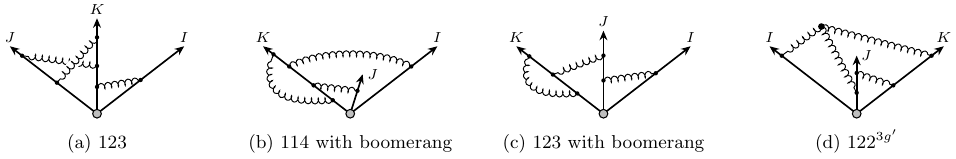}
\caption{Three-loop tripole diagrams computed previously~\cite{Falcioni:2014pka,Gardi:2021gzz,Henn:2023bba}: the MGEWs (a)--(c) and the web (d), which has a bulk vertex. The Wilson lines \(I\), \(J\) and \(K\) emerge from the hard vertex, shown in grey. The three digits count the attachments to the three lines, and a boomerang is a gluon exchanged between two points on the same line. The three-gluon vertex, \(3g\), connects all three lines in (d); the prime distinguishes this web from that of Fig.~\ref{fig:new-diagrams}(d), where it connects only two. Each diagram represents all orderings of its attachments and all assignments of the three lines. Counterterms are not shown.}
\label{fig:known-diagrams}
\end{figure*}

\begin{figure*}[!t]
\centering
\setlength{\abovecaptionskip}{3pt}\includegraphics[scale=0.88,page=2]{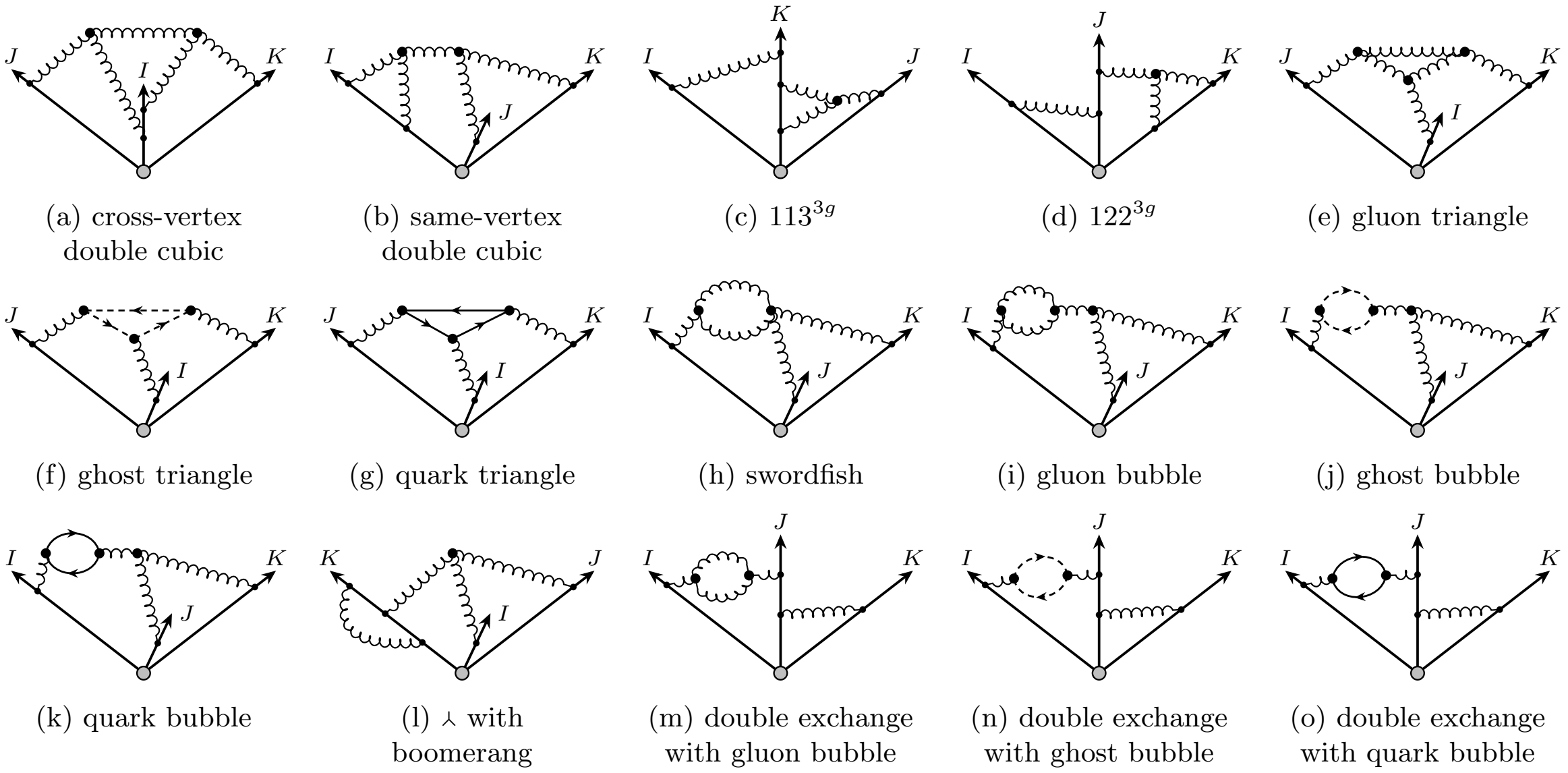}
\caption{Three-loop tripole diagrams computed in this work, in the notation of Fig.~\ref{fig:known-diagrams}. All have bulk vertices. A self-energy is inserted in one of the gluons of \(W_{\threestar}\) in (i)--(k), and of two gluon exchanges in (m)--(o). In (l) \(W_{\threestar}\) is accompanied by a boomerang.}
\label{fig:new-diagrams}
\end{figure*}

\suppressfloats[t]
\emph{Appendix: Bootstrapping three-loop webs.}---Of the 19 classes of Wilson-line diagrams that contribute to the three-loop tripole, four, shown in Fig.~\ref{fig:known-diagrams}, have previously been computed~\cite{Falcioni:2014pka,Gardi:2021gzz,Henn:2023bba}. We compute the remaining 15, shown in Fig.~\ref{fig:new-diagrams}; for details see Ref.~\cite{Gardi:TripoleCompanion}. The weights and letters of all webs are listed in Table~\ref{tab:webs}. Each web is renormalized by \(\overline{\rm MS}\) counterterms and combined with the commutators of lower-order webs that remove its remaining subdivergences~\cite{Gardi:2011yz}, as in Eq.~(1.15) of Ref.~\cite{Gardi:2013saa}. The simple pole of this subtracted web, multiplied by \(-6\), is its contribution to the soft anomalous dimension.

\begin{figure}[t]
\centering
\includegraphics[width=\columnwidth]{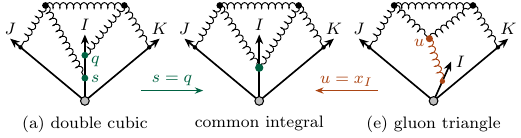}
\caption{The double cubic (a) and the gluon triangle (e) of Fig.~\ref{fig:new-diagrams} yield the same five-propagator integral. In (a), integration by parts along line \(I\) acts on the ordering of the two attachments, \(\partial_s[\tfrac12\operatorname{sgn}(s-q)]=\delta(s-q)\). In (e), the contraction of two vertex derivatives gives a d'Alembertian acting on the propagator from \(u\) to line \(I\), which sets \(u=x_I\) by Eq.~\eqref{eq:scalar-propagator}.}
\label{fig:common-kernel}
\end{figure}

\emph{Combining webs.} The double cubic web (a) consists of two diagrams, which differ by the order of the attachments \(s\) and \(q\) on line \(I\), or equivalently by the interchange of lines \(J\) and \(K\). Since the tripole colour structure is antisymmetric under this interchange, the two diagrams enter with a relative minus sign. As a result, when a derivative along line \(I\) is integrated by parts, the boundary terms at \(s=q\) add up instead of cancelling, leaving a term localized where the two attachments meet. In the gluon triangle (e), a d'Alembertian in the numerator localizes a vertex on line \(I\), leading to the same five-propagator integral, Fig.~\ref{fig:common-kernel}. In both cases one derivative is left in the numerator. The terms where it acts on a propagator attached to line \(J\) or \(K\) cancel between (a) and (e), as in a Ward identity. The terms of (e) localized on lines \(J\) and \(K\) combine in the same way with the other permutations of (a). We therefore treat (e) and (a), summed over the three permutations, as a single web.

\begin{table*}[!t]
\caption{Weights and letters of the subtracted webs of Figs.~\ref{fig:known-diagrams} and~\ref{fig:new-diagrams}, summed over the assignments of the three lines. The entries give the number of letters appearing at each weight: 3 stands for \(\alpha_{ij}\), 6 for \(\alpha_{ij}\) and \(1-\alpha_{ij}^2\), and 10 for the full alphabet of Eq.~\eqref{eq:sf-alphabet}, which includes the coupled letters. Separately, (a) and (e) of Fig.~\ref{fig:new-diagrams} have sixteen letters.}
\label{tab:webs}
\begin{ruledtabular}
\begin{tabular}{c|ccc|cccccc|c}
 & \multicolumn{3}{c|}{Fig.~\ref{fig:known-diagrams}} & \multicolumn{6}{c|}{Fig.~\ref{fig:new-diagrams}} & Sum of\\
Weight & (a) & (b), (c) & (d) & (a)\(\,+\,\)(e) & (b) & (c), (d) & (f)--(k) & (l) & (m)--(o) & all webs\\
\hline
5 & 6 &   & 10 & 10 & 3 & 6 &    &   &   & 6\\
4 &   & 6 &    & 10 & 3 & 6 & 10 & 6 &   & 6\\
3 &   & 6 &    & 3  &   & 3 & 3  & 3 & 6 & 6\\
\end{tabular}
\end{ruledtabular}
\end{table*}

\emph{Reducing the webs.} As in Sec.~\ref{sec:two-loop-localizations}, we separate the numerators and define form factors. Contractions of derivatives localize bulk vertices, while total derivatives along a Wilson line give rise to boundary terms at the endpoints of the line or where two attachments coincide, as in Fig.~\ref{fig:common-kernel}. We find that, beyond products of single-angle functions, only two functions that couple all three cusp angles are required. The first is the coefficient of \(r_{IJ}r_{IK}\) in the combination of (a) and (e). The same function appears in the web of Fig.~\ref{fig:known-diagrams}(d), when integration by parts brings the two attachments on one line together. Up to products of single-angle functions, which we determine below, it is therefore known: it is the function \(g_{--}(\alpha_{JK},\alpha_{IK},\alpha_{IJ})\) of Ref.~\cite{Henn:2023bba}, which has weight five and the letters
\begin{equation}
    \big\{\alpha_{ij},\,1-\alpha_{ij}^2,\,1+\alpha^{\phantom{\sigma}}_{12}\alpha_{13}^{\sigma}\alpha_{23}^{\tau}\big\},\quad i<j,\quad \sigma,\tau=\pm1\,,
\label{eq:sf-alphabet}
\end{equation}
the last four of which couple the three angles.

The second function arises from \(W_{\threestar}\) at the next order in \(\epsilon\). When a one-loop subdiagram is integrated out, as in the swordfish, Fig.~\ref{fig:new-diagrams}(h), or the common integral of Fig.~\ref{fig:common-kernel}, the \(\epsilon\)-dependent power of one propagator differs from the others. Expanding in \(\epsilon\) then inserts logarithms of the propagators in Eq.~\eqref{eq:form-factor-definition}. With \(D_L=D(x_L\!-z)\), we define the form factor \(w^{(1)}_{(K)(IJ)}\) by replacing there
\begin{equation}
\prod_L D_L\;\to\;\log\!\left(\frac{D_K^2}{D_I\,D_J}\right)\prod_L D_L\,.
\label{eq:w1-definition}
\end{equation}

\emph{Web-by-web d'Alembertian bootstrap.} For each web we solve the d'Alembertian equations for the form factors that remain after the reduction step, using additional information on their analytic structure. We describe this for \(w^{(1)}_{(K)(IJ)}\), which enters the webs multiplied by \(r_{IJ}\), as in Eq.~\eqref{eq:Y-form-factors}. Splitting the logarithm in Eq.~\eqref{eq:w1-definition} gives \(w^{(1)}_{(K)(IJ)}=u_{KI}+u_{KJ}\), containing \(\log(D_K/D_I)\) and \(\log(D_K/D_J)\), respectively. Since the derivative \(\partial_{x_I}-\partial_{x_J}\) in Eq.~\eqref{eq:form-factor-definition} is odd under \(I\leftrightarrow J\), this interchange takes \(u_{KJ}\) to \(-u_{KI}\), and it is enough to determine \(u_{KJ}\). There, the logarithm does not involve the propagator on line \(I\), and the d'Alembertian in \(\beta_I\) localizes the vertex. With \(\widehat\Box_{IJ}\) defined as in Eq.~\eqref{eq:box-hat}, we find
\begin{align}
\widehat\Box_{IJ}u_{KJ}={}&2M_{IJ}-4\xi_IM_{IK}+2(r_{IJ}\xi_I-r_{IK})\notag\\
&\times\bigl(L_{IK}M_{IJ}-L_{IJ}M_{IK}-2L_{IJ}L_{IK}\bigr),
\label{eq:w1-source}
\end{align}
with \(\xi_I\) as in Eq.~\eqref{eq:rest-frame-angle} and \(M_{IJ}=M_{100}(\alpha_{IJ})\). As in Eq.~\eqref{eq:pde-w111-leg1}, the source contains only products of single-angle functions, now of weights two and three, and \(\alpha_{JK}\) enters only through \(\xi_I\). This time, however, the terms with and without \(\xi_I\) cannot be matched by single-angle functions, so \(u_{KJ}\) must couple the three angles. The coupled letters in Eq.~\eqref{eq:sf-alphabet} are the natural candidates: they vanish where \(\xi_I^2=1\), Eq.~\eqref{eq:xi-factorized}. There, the second derivatives in \(\widehat\Box_{IJ}\) combine into a perfect square, \((\partial_{IJ}\pm\partial_{IK})^2\), and solutions can develop logarithmic singularities. Since the reduced d'Alembertian lowers the weight by one or two, we expect \(u_{KJ}\) to have weight four. We therefore write an ansatz of this weight with the letters in Eq.~\eqref{eq:sf-alphabet}, and constrain it by integrability, the first-entry condition (only the \(\alpha_{ij}\) can appear in the leftmost entry of the symbol), symmetry under the inversion of each \(\alpha_{ij}\) and, crucially, the d'Alembertian equation itself. The remaining freedom is removed by regularity below threshold~\cite{Gardi:TripoleCompanion}: \(u_{KJ}\) has no singularity at \(\xi_I^2=1\), where the three velocities are coplanar, and it vanishes at \(\Delta_{IJ}=0\), cancelling the pole of \(1/\Delta_{IJ}\) in Eq.~\eqref{eq:form-factor-definition}. As at two loops, the solution is then unique, which confirms the assumed weight and alphabet. This determines the full function, including terms with \(\pi^2\) and \(\zeta(3)\), and not only its symbol.

The first function, the coefficient of \(r_{IJ}r_{IK}\) in the combination of (a) and (e), is determined in the same way, using one d'Alembertian for each of its two vertices. Up to normalization, it equals \(g_{--}\) plus terms of the form \(L_{IJ}f(\alpha_{IK})-L_{IK}f(\alpha_{IJ})\), with \(f\) a single-angle function of weight four. Although \(g_{--}\) and \(w^{(1)}\) arise from different integrals, they are related,
\begin{equation}
\widehat\Box_{JI}\,g_{--}
=\tfrac16\bigl(\partial_{IK}+\xi_I\,\partial_{IJ}\bigr)w^{(1)}_{(K)(IJ)}+\ldots\,,
\label{eq:g-w1-relation}
\end{equation}
with the ellipsis containing only the logarithms \(L_{IJ}\) and the MGEW functions \(M_{100}\) and \(M_{011}\) of SM Sec.~\ref{sec:em-one-cusp}. The d'Alembertian thus links functions of increasing complexity: products of single-angle functions form the source for \(w^{(1)}\), which in turn enters the source for \(g_{--}\). The combination of (a) and (e) is essential here: separately, each involves six additional, quadratic letters, \(\alpha_{IJ}(1+\alpha_{JK}^2)+\alpha_{IK}\alpha_{JK}(1+\alpha_{IJ}^2)\) and permutations, which also appear as denominators of rational prefactors. 

\emph{Summing over webs.} The function \(g_{--}\) cancels between the combination of (a) and (e) and the web of Fig.~\ref{fig:known-diagrams}(d), and \(w^{(1)}\) between Figs.~\ref{fig:new-diagrams}(g) and~\ref{fig:new-diagrams}(k) for the quark loops, and among (a), (e), (f) and (h)--(j) for the remaining diagrams. This leaves only products of single-angle functions, none of which involves all three angles, owing in part to the antisymmetry of the tripole.

\clearpage
\predisplaypenalty=10000
\onecolumngrid
\section*{Supplemental Material}

\setcounter{section}{0}
\setcounter{secnumdepth}{2}
\renewcommand{\thesection}{\Alph{section}}
\renewcommand{\thesubsection}{\thesection.\arabic{subsection}}
\renewcommand{\theHsection}{supplement.\arabic{section}}
\setcounter{equation}{0}
\renewcommand{\theequation}{S\arabic{equation}}
\renewcommand{\theHequation}{supplement.\arabic{equation}}
\makeatletter
\renewcommand{\p@subsection}{}
\makeatother

\section{The d'Alembertian approach to the tripole}
\label{sec:em-cubic-web}

This section provides details of the d'Alembertian approach of Sec.~\ref{sec:two-loop-localizations}. The first three subsections are general, and apply at both two and three loops: we show how the letters that couple the three angles arise, derive the reduced d'Alembertian, also in \(d\) dimensions, and explain why its solutions are unique. The last subsection completes the calculation of the two-loop web \(W_{\threestar}\).

\subsection{The letters that couple the three angles}
\label{sec:em-coupled-letters}

In the rest frame of line 1, \(\Delta_{1J}\) is proportional to the length of the spatial part of \(\beta_J\), so \(\xi_1\) in Eq.~\eqref{eq:rest-frame-angle} is indeed \(\cos\theta\), with \(\theta\) the angle between lines 2 and 3 in this frame. In terms of the cusp variables,
\begin{equation}
\xi_1=\frac{(1+\alpha_{12}^2)(1+\alpha_{13}^2)+2\,\alpha_{12}\alpha_{13}\,(\alpha_{23}+\alpha_{23}^{-1})}{(1-\alpha_{12}^2)(1-\alpha_{13}^2)}\,.
\label{eq:cos-alpha}
\end{equation}
Adding or subtracting one, the numerator factorizes,
\begin{equation}
\xi_1+1=\frac{2\,(1+\alpha_{12}\alpha_{13}\alpha_{23})(1+\alpha_{12}\alpha_{13}\alpha_{23}^{-1})}{(1-\alpha_{12}^2)(1-\alpha_{13}^2)}\,,\qquad
\xi_1-1=\frac{2\,(\alpha_{12}+\alpha_{13}\alpha_{23})(\alpha_{12}+\alpha_{13}\alpha_{23}^{-1})}{(1-\alpha_{12}^2)(1-\alpha_{13}^2)}\,,
\label{eq:xi-factorized}
\end{equation}
so the factors in the numerators vanish at \(\theta=\pi\) and \(\theta=0\), respectively, where the three velocities are coplanar. Such factors appear in various integrals starting from two loops. They are the four letters in Eq.~\eqref{eq:sf-alphabet} that couple the three angles, and they also enter rational factors, through the inverse of the Gram determinant of the three velocities, \(\Delta_{12}^2\Delta_{13}^2(1-\xi_1^2)/\beta_1^2\). They do not, however, correspond to physical singularities. In the Euclidean region, \(\alpha_{IJ}>0\), none of these factors vanishes. Between pseudothreshold and threshold, where \(|\alpha_{IJ}|=1\), they do vanish for coplanar velocities, but the integrals are regular there (see Sec.~\ref{sec:em-cubic-inversion}). Regularity does not exclude these factors as letters: it only restricts the entries of the symbol in which they can appear. They do appear in individual webs, but cancel in the sum, so that they are absent from the tripole.

\subsection{The reduced d'Alembertian}
\label{sec:em-velocity-box}

We now derive Eq.~\eqref{eq:box-hat}, which holds for the d'Alembertian with respect to any of the velocities after relabelling the lines. We work at \(0<\alpha_{12},\alpha_{13}<1\), with \(\Delta_{12}\) and \(\Delta_{13}\) positive, and continue the result. Differentiating \(L_{12}\) and \(L_{13}\) with respect to \(\beta_1\) in four dimensions gives
\begin{equation*}
\beta_1^2\,(\partial_{\beta_1}L_{12})^2=-4,\qquad
\beta_1^2\,\partial_{\beta_1}L_{12}\cdot\partial_{\beta_1}L_{13}=-4\xi_1,\qquad
\beta_1^2\,\Box_{\beta_1}L_{12}=4r_{12},
\end{equation*}
and similarly for \(L_{13}\). By the chain rule, on any function \(f\) of the cusp variables,
\begin{equation}
-\tfrac14\,\beta_1^2\,\Box_{\beta_1}f
=\bigl[\partial_{12}^2+\partial_{13}^2+2\xi_1\,\partial_{12}\partial_{13}-r_{12}\partial_{12}-r_{13}\partial_{13}\bigr]f\,.
\label{eq:velocity-box-log}
\end{equation}
In Eq.~\eqref{eq:box-hat} the function is divided by \(\Delta_{12}\), which satisfies \(\Box_{\beta_1}\Delta_{12}^{-1}=0\) away from \(\Delta_{12}=0\). The product rule therefore gives
\begin{equation*}
-\tfrac14\,\beta_1^2\,\Delta_{12}\,\Box_{\beta_1}\frac{f}{\Delta_{12}}
=-\tfrac14\,\beta_1^2\,\Box_{\beta_1}f
-\tfrac12\,\beta_1^2\,\Delta_{12}\,\bigl(\partial_{\beta_1}\Delta_{12}^{-1}\bigr)\cdot\bigl(\partial_{\beta_1}L_{12}\,\partial_{12}f+\partial_{\beta_1}L_{13}\,\partial_{13}f\bigr)\,.
\end{equation*}
Using
\begin{equation*}
\beta_1^2\,\partial_{\beta_1}\Delta_{12}^{-1}\cdot\partial_{\beta_1}L_{12}=-\frac{2r_{12}}{\Delta_{12}}\,,\qquad
\beta_1^2\,\partial_{\beta_1}\Delta_{12}^{-1}\cdot\partial_{\beta_1}L_{13}=-\frac{2r_{12}\,\xi_1}{\Delta_{12}}
\end{equation*}
in the second term and Eq.~\eqref{eq:velocity-box-log} in the first, we obtain
\begin{align*}
\widehat\Box_{12}f
&=\bigl[\partial_{12}^2+\partial_{13}^2+2\xi_1\,\partial_{12}\partial_{13}-r_{12}\partial_{12}-r_{13}\partial_{13}\bigr]f
+r_{12}\bigl[\partial_{12}+\xi_1\,\partial_{13}\bigr]f\\
&=\bigl[\partial_{12}^2+\partial_{13}^2+2\xi_1\,\partial_{12}\partial_{13}+(r_{12}\,\xi_1-r_{13})\,\partial_{13}\bigr]f\,,
\end{align*}
which is Eq.~\eqref{eq:box-hat}. The terms linear in \(\partial_{12}\) have cancelled.

The derivation extends to \(d=4-2\epsilon\) dimensions. The scalar products of the gradients above do not depend on the dimension, but the second derivatives do,
\begin{equation*}
\beta_1^2\,\Box^{(d)}_{\beta_1}L_{1J}=4(1-\epsilon)\,r_{1J}\,,\qquad
\beta_1^2\,\Box^{(d)}_{\beta_1}\Delta_{12}^{-1}=-2\epsilon\,\frac{r_{12}^2-1}{\Delta_{12}}\,.
\end{equation*}
Repeating the same steps, we find
\begin{equation}
-\tfrac14\,\beta_1^2\,\Delta_{12}\,\Box^{(d)}_{\beta_1}\frac{f}{\Delta_{12}}
=\widehat\Box_{12}f+\epsilon\Bigl[r_{12}\partial_{12}+r_{13}\partial_{13}+\tfrac12\bigl(r_{12}^2-1\bigr)\Bigr]f\,.
\label{eq:box-hat-d}
\end{equation}
When \(f\) is expanded in~\(\epsilon\), each order therefore contributes to the equation for the next. At first order in~\(\epsilon\), Eq.~\eqref{eq:box-hat-d} is used for the swordfish, Fig.~\ref{fig:new-diagrams}(h), for the weight-four part of the combination of (a) and (e), and for the cubic subwebs of (c) and (d). In Eq.~\eqref{eq:w1-source} these terms are absent, because \(w^{(1)}_{(K)(IJ)}\) is defined there by a four-dimensional integral, Eq.~\eqref{eq:w1-definition}.

\subsection{Uniqueness of the solution}
\label{sec:em-cubic-inversion}

We wish to establish that the d'Alembertian equation, together with simple regularity conditions, determines a function of the velocities completely. The intuition is that any nonzero solution of \(\Box_{\beta_1}h=0\) that scales as the inverse length of \(\beta_1\), as the form factors do, must be singular for some direction of \(\beta_1\), whereas the regularity conditions exclude such singularities. The argument holds for any number of Wilson lines.

\emph{Kinematics.} The pseudothreshold and the threshold in the invariant \(s_{IJ}\) correspond to \(\alpha_{IJ}=1\) and \(\alpha_{IJ}=-1\), respectively~\cite{Gardi:2026bootstrap}. Below pseudothreshold \(\alpha_{IJ}>0\), which is the Euclidean region, and above threshold \(\alpha_{IJ}<0\). We consider here the region between them for all pairs, where \(|\widehat\beta_I\cdot\widehat\beta_J|<1\), and continue the normalized velocities \(\widehat\beta_I\) to unit vectors \(n_I\) in a four-dimensional space with Euclidean metric, such that \(\widehat\beta_I\cdot\widehat\beta_J=n_I\cdot n_J\). The cusp variables are then phases,
\begin{equation}
\alpha_{IJ}=e^{i\eta_{IJ}}\,,\qquad \eta_{IJ}=\arccos(-n_I\cdot n_J)\,,\qquad 0<\eta_{IJ}<\pi\,,
\label{eq:Euclidean-angles}
\end{equation}
with the pseudothreshold at \(\eta_{IJ}=0\) and the threshold at \(\eta_{IJ}=\pi\). It follows that \(L_{IJ}=2i\eta_{IJ}\), \(r_{IJ}=i\cot\eta_{IJ}\) and, for unit vectors, \(\Delta_{IJ}=-i\sin\eta_{IJ}\). We keep all the vectors \(n_J\) with \(J\neq1\) fixed, while \(n_1\) moves on the unit sphere \(S^3\). The isolated points \(n_1=n_J\) (collinear) and \(n_1=-n_J\) (anticollinear) on this sphere are special. They correspond to the threshold and the pseudothreshold, respectively, and \(\Delta_{1J}\) vanishes at both. For brevity we refer to all of them as collinear points.

\emph{Statement.} Let \(\Phi(\beta_1)\) be a function of the four-vector \(\beta_1\) at fixed \(\beta_J\), \(J\neq1\), with a given \(\Box_{\beta_1}\Phi\). In the region of Eq.~\eqref{eq:Euclidean-angles}, \(\Phi\) is unique if
\begin{enumerate}
\item[(i)] it is homogeneous of degree \(-1\) in \(\beta_1\);
\item[(ii)] it is smooth away from the collinear points, including where a Gram determinant vanishes because \(n_1\) lies in the space spanned by two or three of the \(n_J\);
\item[(iii)] at the collinear points, \(n_1=\pm n_J\), it grows more slowly than the inverse distance from them.
\end{enumerate}

\emph{Proof.} The difference \(h(\beta_1)\) of two such functions satisfies \(\Box_{\beta_1}h=0\) as well as (i)--(iii). With \(\beta_1=b\,n_1\), where \(b\) is the length of \(\beta_1\), condition (i) gives \(h(\beta_1)=h(n_1)/b\), so \(h\) is determined by its values on the unit sphere, and the four-dimensional Laplacian becomes
\begin{equation}
\Bigl[\partial_b^2+\frac{3}{b}\,\partial_b+\frac{1}{b^2}\nabla^2_{S^3}\Bigr]\frac{h(n_1)}{b}
=\frac{1}{b^3}\bigl(\nabla^2_{S^3}-1\bigr)h(n_1)=0\,,
\label{eq:sphere-laplacian}
\end{equation}
where \(\nabla^2_{S^3}\) is the Laplace--Beltrami operator on the unit sphere. It remains to consider the collinear points. A solution of this equation that is singular at an isolated point behaves there like a singular solution of the Laplace equation in three dimensions, and thus grows at least as the inverse distance. This is excluded by (iii), so \(h\) is smooth on the entire sphere. We may then multiply Eq.~\eqref{eq:sphere-laplacian} by \(h^*\) and integrate over the sphere,
\begin{equation}
0=\int_{S^3}\!\dd\Omega\;h^*\bigl(\nabla^2_{S^3}-1\bigr)h
=\int_{S^3}\!\dd\Omega\,\Bigl[\nabla_{S^3}\!\cdot\bigl(h^*\nabla_{S^3}h\bigr)-|\nabla_{S^3}h|^2-|h|^2\Bigr]
=-\int_{S^3}\!\dd\Omega\,\bigl(|\nabla_{S^3}h|^2+|h|^2\bigr)\,,
\label{eq:sphere-energy}
\end{equation}
where the total divergence integrates to zero by Gauss's theorem, since the sphere has no boundary and \(h\) is smooth. If instead \(h\) grew as the inverse distance \(\delta^{-1}\) from a collinear point, the flux of \(h^*\nabla_{S^3}h\) through a small two-sphere surrounding this point would diverge as \(\delta^{-1}\), and this term could not be dropped. The two remaining terms have the same sign, and therefore \(h=0\).

\emph{Role of the conditions.} All three conditions are needed. Each of them excludes solutions \(h\) of the homogeneous equation, \(\Box_{\beta_1}h=0\), for example
\begin{equation}
\begin{array}{lll}
\text{(i)} & h=1\,,\quad h=1/\beta_1^2 & \text{smooth on the sphere, but of degrees 0 and \(-2\),}\\[3pt]
\text{(ii)} & h\simeq\log(1-\xi_1^2) & \text{singular where \(n_1\) is coplanar with \(n_2\) and \(n_3\),}\\[3pt]
\text{(iii)} & h=1/\Delta_{12}\,,\quad h=L_{12}/\Delta_{12}\quad & \text{growing as \(\delta^{-1}\) at \(n_1=\pm n_2\) and at \(n_1=n_2\), respectively.}
\end{array}
\label{eq:homogeneous-examples}
\end{equation}
Consider condition (ii) further. With three lines, coplanar velocities are the only configuration away from the collinear points where a Gram determinant vanishes. With more lines, this happens also where \(n_1\) lies in the space spanned by three of the \(n_J\). There a homogeneous solution can remain finite, with only its derivative being discontinuous, which is why (ii) requires smoothness. Larger sets of vectors need not be considered, since four linearly independent vectors span the entire space.

\emph{Letters that couple the three angles.} By Eq.~\eqref{eq:xi-factorized}, \(\log(1-\xi_1^2)\) contains the logarithms of the letters that couple the three angles. Condition (ii) does not exclude these letters, but restricts how they appear. For example, the form factor \(w^{(1)}_{(K)(IJ)}\) in Eq.~\eqref{eq:w1-definition} depends on them through a function \(H(S)\) of weight three,
\begin{equation}
\frac{\dd H}{\dd S}=-\frac14\bigl(\pi^2-S^2\bigr)\tan\frac S2\,,\qquad S=\eta_{12}+\eta_{13}+\eta_{23}\,,
\label{eq:coupled-H}
\end{equation}
and three similar terms, where the sign of one of the angles is reversed. The letter \(1+\alpha_{12}\alpha_{13}\alpha_{23}=1+e^{iS}\) vanishes at \(S=\pm\pi\), where \(\tan(S/2)\) has a pole. By condition (ii), this pole must be cancelled by the coefficient of \(\tan(S/2)\,\dd S\). This holds in general, and determines where the letter can first appear. The entries that precede it then contain no coupled letters, and integrability requires the coefficient to depend on the angles only through \(S\). The symmetry under inversion of the \(\alpha_{IJ}\), which takes \(S\) to \(-S\), requires it to be even or odd in \(S\). With one preceding entry, the coefficient could only be proportional to \(\pi\) or to \(S\), neither of which vanishes at \(S=\pm\pi\). With two, it must be proportional to \(\pi^2-S^2\), as in Eq.~\eqref{eq:coupled-H}. The letter therefore cannot appear before the third entry of the symbol. The condition also fixes the term with \(\pi^2\), to which the symbol is not sensitive.

\emph{Form factors.} The three conditions hold for any form factor that depends on \(\beta_1\) only through a single propagator, connecting line 1 to a bulk vertex \(z\). An example is \(\Phi=w_{(3)(12)}/\Delta_{12}\) in Eq.~\eqref{eq:form-factor-definition}. Setting \(y_1=1\), as below Eq.~\eqref{eq:localized-w312}, and integrating by parts over \(z\) so that no derivative acts on this propagator, we have
\begin{equation}
\Phi(\beta_1)=\frac{i}{16\pi^2}\int\!\dd^4z\,D(\beta_1-z)\,\rho(z)\,,\qquad \Box_{\beta_1}\Phi(\beta_1)=\rho(\beta_1)\,,
\label{eq:form-factor-potential}
\end{equation}
where \(\rho\) depends only on the other lines, and the second relation follows from the first by Eq.~\eqref{eq:scalar-propagator}. Thus \(\Phi\) is the potential generated by the charge density \(\rho\), and the d'Alembertian equation is the corresponding Poisson equation. The conditions then follow:
\begin{enumerate}
\item[(i)] Under \(\beta_1\to\lambda\beta_1\) the integrated form factor \(w_{(3)(12)}\) is invariant, while \(\Delta_{12}\to\lambda\Delta_{12}\). Hence \(\Phi(\lambda\beta_1)=\lambda^{-1}\Phi(\beta_1)\).
\item[(ii)] The density \(\rho\) is generated by propagators emitted from the other lines, so it is singular only on these lines. The potential is smooth away from them.
\item[(iii)] At a small distance \(\delta\) from line \(J\), a potential growing as \(Q/\delta\) requires a finite charge \(Q\) per unit length localized on the line itself. The density \(\rho\) contains no such \(\delta\)-function term, which would require a d'Alembertian acting on a propagator emitted from the line, while the cubic vertex contains a single derivative. Since the integral in Eq.~\eqref{eq:form-factor-potential} converges, the charge within a distance \(\delta\) of the line then vanishes for \(\delta\to0\),
\begin{equation*}
Q(\delta)\propto\int_{|z_\perp|<\delta}\!\dd^3z_\perp\,\rho(z)\;\longrightarrow\;0\,,
\end{equation*}
where \(z_\perp\) are the components of \(z\) transverse to the line. Hence \(\Phi\) grows more slowly than \(1/\delta\).
\end{enumerate}

The solution in Eq.~\eqref{eq:w312-spectator-solution} satisfies the same conditions: it is a polynomial in the angles \(\eta_{IJ}\), and divided by \(\Delta_{12}\) it remains bounded at \(n_1=\pm n_2\) and \(n_1=\pm n_3\), since it vanishes wherever \(\Delta_{12}\) does. It is therefore the form factor. The argument applies equally to \(u_{KJ}\) in Eq.~\eqref{eq:w1-source}, with the d'Alembertian in \(\beta_I\), because the logarithm \(\log(D_K/D_J)\) does not depend on \(\beta_I\) and only modifies \(\rho\). In practice, the ansatz for \(u_{KJ}\) itself grows at most logarithmically at the collinear points. The conditions then amount to requiring that \(u_{KJ}\) has no singularity at \(\xi_I^2=1\) and that it vanishes at \(\Delta_{IJ}=0\), cancelling the pole of \(1/\Delta_{IJ}\). Once a form factor is known between pseudothreshold and threshold, it follows elsewhere by analytic continuation. In particular, it extends to the Euclidean region through \(\alpha_{IJ}=1\), since the pseudothreshold is not a singularity on the physical sheet~\cite{Gardi:2026bootstrap}.

\emph{Coulomb poles.} Near the threshold \(\alpha_{1J}=-1\), the distance \(\delta\) between \(n_1\) and \(n_J\) is proportional to the relative velocity \(v\) of the two partons. A form factor \(\Phi\) that grows as \(\delta^{-1}\) there thus has a Coulomb pole, \(1/v\). Condition (iii) excludes such poles, but they do occur in other form factors, where line 1 is not connected by a single propagator to a bulk vertex. For example, a gluon exchanged between lines 1 and \(J\) gives \(L_{1J}/\Delta_{1J}\). Here the pole reflects a delta function in \(\Box_{\beta_1}\Phi\) at \(n_1=n_J\), which arises from the propagator connecting the two lines and is not seen at generic kinematics. The coefficient of the pole is then needed in addition to the equation. To see this, let \(\Phi\) satisfy (i) and (ii), let it grow more slowly than \(\delta^{-1}\) at pseudothreshold, and more slowly than \(\delta^{-2}\) at threshold. The difference \(h\) of two such functions with the same \(\Box_{\beta_1}\Phi\) can only have poles \(\delta^{-1}\) at the points \(n_1=n_J\). Subtracting them leaves a solution of the homogeneous equation that satisfies (i)--(iii) and therefore vanishes. Hence
\begin{equation}
h=\sum_{J\neq1}c_J\,\frac{L_{1J}}{\Delta_{1J}}\,,
\label{eq:coulomb-ambiguity}
\end{equation}
where the \(c_J\) depend only on the angles between the other lines. Specifying the coefficient of \(\delta^{-1}\) at each threshold fixes the \(c_J\), and \(\Phi\) is again unique. In every web that contributes to the three-loop tripole, the Coulomb poles cancel in the sum over the assignments of the three lines. This follows from the antisymmetry of the tripole: the coefficient of the pole at \(\alpha_{12}=-1\) is antisymmetric under the interchange of \(\alpha_{13}\) and \(\alpha_{23}\), which become equal there.

\subsection{The two-loop cubic web}
\label{sec:em-cubic-normalization}

To derive the source in Eq.~\eqref{eq:pde-w111-leg1}, we set \(y_1=1\) in Eq.~\eqref{eq:localized-w312}. The derivative \(\beta_3\cdot(\partial_{x_1}-\partial_{x_2})\) acts twice on \(D(x_1-x_2)\) and once on \(D(x_1-x_3)\), where it equals \(-\partial_{y_3}\) and leaves only the boundary term at \(y_3=0\). Hence
\begin{equation*}
\Box_{\beta_1}\frac{w_{(3)(12)}}{\Delta_{12}}=
2\,\beta_3\cdot\partial_{\beta_1}\!\left[\int_0^\infty\!\dd y_2\,D(\beta_1-y_2\beta_2)\right]
\int_0^\infty\!\dd y_3\,D(\beta_1-y_3\beta_3)
+D(\beta_1)\int_0^\infty\!\dd y_2\,D(\beta_1-y_2\beta_2)\,,
\end{equation*}
where \(D(\beta_1)=-4/\beta_1^2\) and each of the remaining integrals gives a single logarithm,
\begin{equation*}
\int_0^\infty\!\dd y\,D(\beta_1-y\beta_J)=\frac{2L_{1J}}{\Delta_{1J}}\,.
\end{equation*}
The remaining derivative acts on \(L_{12}\) and on the factor \(\Delta_{12}^{-1}\),
\begin{equation*}
\beta_3\cdot\partial_{\beta_1}L_{12}=-\frac{2\xi_1\,\Delta_{13}}{\beta_1^2}\,,\qquad
\beta_3\cdot\partial_{\beta_1}\Delta_{12}^{-1}=\frac{(r_{13}-r_{12}\,\xi_1)\,\Delta_{13}}{\beta_1^2\,\Delta_{12}}\,.
\end{equation*}
These give the second and third terms of the source in Eq.~\eqref{eq:pde-w111-leg1}, respectively, and the boundary term gives the first.

The contribution of this web to the tripole follows from the solution in Eq.~\eqref{eq:w312-spectator-solution}. Inserting the form factors in Eq.~\eqref{eq:Y-form-factors} gives \(W_{\threestar}^{(-1)}=\tfrac{i}{4}\Alt[g_1,L^2]\), with \(g_1\) defined in Eq.~\eqref{eq:g1} and the antisymmetric combination \(\Alt\) in Eq.~\eqref{eq:alternant}. The couplings to the Wilson lines and the cubic vertex supply the factor \(-i\,\tripcolour\), so the web contributes \(\tfrac14\tripcolour\,\Alt[g_1,L^2]\) to the coefficient of \(a^2/\epsilon\). The running of the coupling in \(d\) dimensions, \(\mu\,\dd a/\dd\mu=-2\epsilon a+\mathcal O(a^2)\), gives a factor \(-4\) in the conversion of this coefficient to the anomalous dimension. The contribution to the tripole is therefore
\begin{equation}
\mathcal T_{123,\threestar}^{(2)}=-\Alt[g_1,L^2]=\Alt[L^2,g_1]\,.
\label{eq:Y}
\end{equation}

\section{The three-loop tripole and its single-angle dipole functions}
\label{sec:em-one-cusp}

\subsection{The tripole in terms of the dipole functions}
\label{sec:em-tripole-explicit}

We first write out the commutator in Eq.~\eqref{eq:commutator}, and its expansion through three loops. With the dipole operators \(\mathbf K\) and \(\mathbf P\) inserted, the tripole is
\begin{equation}
\begin{split}
\tripcolour\,\Trp&=\frac12\biggl[\sum_{I<J}{\mathcal K}(\alpha_{IJ})\,\mathbf T_I\cdot\mathbf T_J\,,\,\sum_{I<J}{\mathcal P}(\alpha_{IJ})\,\mathbf T_I\cdot\mathbf T_J\biggr]\\
&=\frac12\,\tripcolour\sum_{\mathrm{cyc}(I,J,K)}\bigl[{\mathcal K}(\alpha_{IJ}){\mathcal P}(\alpha_{IK})-{\mathcal P}(\alpha_{IJ}){\mathcal K}(\alpha_{IK})\bigr]\,,
\end{split}
\label{eq:commutator-explicit}
\end{equation}
where the sums over \(I<J\) run over the three pairs of the triple \(123\). The second equality follows from \([\mathbf T_1\cdot\mathbf T_2,\mathbf T_1\cdot\mathbf T_3]=\tripcolour\) and its cyclic permutations. The cyclic sum is the combination \(\Alt[{\mathcal K},{\mathcal P}]\) of Eq.~\eqref{eq:alternant}, and has six terms,
\begin{equation}
\begin{split}
\Trp=\frac12\bigl[&{\mathcal K}(\alpha_{12}){\mathcal P}(\alpha_{13})-{\mathcal K}(\alpha_{13}){\mathcal P}(\alpha_{12})-{\mathcal K}(\alpha_{12}){\mathcal P}(\alpha_{23})\\
&+{\mathcal K}(\alpha_{23}){\mathcal P}(\alpha_{12})+{\mathcal K}(\alpha_{13}){\mathcal P}(\alpha_{23})-{\mathcal K}(\alpha_{23}){\mathcal P}(\alpha_{13})\bigr]\,.
\end{split}
\label{TripoleExpand}
\end{equation}
Both kernels start at order \(a\). The coefficient of \(a^2\) in \(\Trp\) therefore involves only their one-loop terms, while the coefficient of \(a^3\) comes from pairing the one-loop term in either kernel with the two-loop term in the other,
\begin{align}
\Trp^{(2)}&=\frac12\,\Alt[{\mathcal K}^{(1)},{\mathcal P}^{(1)}]\,,\label{eq:T2-explicit}\\
\Trp^{(3)}&=\frac12\,\Bigl(\Alt[{\mathcal K}^{(1)},{\mathcal P}^{(2)}]+\Alt[{\mathcal K}^{(2)},{\mathcal P}^{(1)}]\Bigr)\,.\label{eq:T3-explicit}
\end{align}
The three-loop terms of the kernels do not enter at this order. We now insert the coefficients of Eq.~\eqref{eq:dipoles}, using that \(\Alt[u,v]\) is antisymmetric in \(u\) and \(v\), and vanishes when either of them is a constant. With \({\mathcal K}^{(1)}=-2g_1\) and \({\mathcal P}^{(1)}=g_2\), Eq.~\eqref{eq:T2-explicit} gives \(\Trp^{(2)}=\Alt[g_2,g_1]\), which is Eq.~\eqref{eq:T2}. The two terms of Eq.~\eqref{eq:T3-explicit} are
\begin{align}
\tfrac12\,\Alt[{\mathcal K}^{(1)},{\mathcal P}^{(2)}]&=\bigl(\kappa-2C_A+4\zeta(2)C_A\bigr)\Alt[g_2,g_1]+C_A\,\Alt[g_1,g_{3,1}+g_4]\,,\nonumber\\
\tfrac12\,\Alt[{\mathcal K}^{(2)},{\mathcal P}^{(1)}]&=\bigl(\kappa-4\zeta(2)C_A\bigr)\Alt[g_2,g_1]+C_A\,\Alt[g_2,g_{3,2}]\,.
\label{eq:T3-pieces}
\end{align}
The terms with \(\zeta(2)\) cancel in the sum, which is Eq.~\eqref{eq:tripole} with \(c=2(\kappa-C_A)\). The functions \(g_1\), \(g_2\), \(g_{3,1}\), \(g_{3,2}\) and \(g_4\) are given next.

\subsection{The single-angle functions}
\label{sec:em-cusp-functions}

All webs that contribute to the tripole, when summed, give products of functions of a single cusp variable \(\alpha\). These can be written in terms of the MGEW functions~\cite{Gardi:2013saa,Falcioni:2014pka}
\begin{equation}
M_{kln}(\alpha)=\int_0^\infty\!\dd s\left[\frac{1}{s+\alpha^{-1}}-\frac{1}{s+\alpha}\right]
\log^k\!\frac{(s+\alpha)(s+\alpha^{-1})}{s^2}\;\log^l\!s\;\log^n\!\frac{1+\alpha s}{1+\alpha^{-1}s}\,,
\label{eq:moments}
\end{equation}
where the nonnegative integers \(k,l,n\) are the powers of the three logarithms, and \(\alpha>0\). The function \(M_{kln}\) has weight \(k+l+n+1\), and the simplest one is \(M_{000}=L=2\log\alpha\). The functions entering the two-loop tripole in Eq.~\eqref{eq:T2} and the three-loop tripole in Eq.~\eqref{eq:tripole} are
\begin{align}
g_1={}&rL\,,\qquad\qquad g_2=L^2+2rM_{100}\,,\nonumber\\
g_{3,1}={}&12M_{011}+24\zeta(3)+3r\bigl[M_{200}-4\zeta(2)L\bigr]\,,\qquad\qquad
g_{3,2}=-\frac{r}{6}L^3-2r^2M_{011}\,,\nonumber\\
g_4={}&\frac{L^4}{12}+8\zeta(2)L^2
+r\left[8M_{120}+2LM_{011}-\left(\frac{L^2}{2}+4\zeta(2)\right)M_{100}-12\zeta(3)L\right]\nonumber\\
&+r^2\left[4M_{111}-\frac12M_{100}^2+\frac12LM_{200}+LM_{020}+\frac{L^4}{24}\right],
\label{eq:blocks}
\end{align}
with \(r=(1+\alpha^2)/(1-\alpha^2)\) as in Eq.~\eqref{eq:r-Delta}. The first index of each \(g\) is its weight.

\subsection{Inversion symmetry and explicit form}
\label{sec:em-classical-tripole}

The scalar product \(\beta_I\cdot\beta_J\) determines \(\alpha\) only up to the inversion \(\alpha\to1/\alpha\), so the tripole must be invariant under it. The rational function \(r\) is odd,
\begin{equation}
r(1/\alpha)=-r(\alpha)\,,\qquad L(1/\alpha)=-L(\alpha)\,,
\end{equation}
and hence the pure function that multiplies \(r^k\) must have parity \((-1)^k\). Inversion symmetry thus relates the transcendental functions to their rational prefactors. This was first noted for MGEWs in Ref.~\cite{Gardi:2013saa}, and it restricts the way in which the functions of Eq.~\eqref{eq:moments} can enter~\cite{Falcioni:2014pka}. Each of them has definite parity: under inversion the bracket and the last logarithm in Eq.~\eqref{eq:moments} change sign, while the other two logarithms are invariant, so
\begin{equation}
M_{kln}(1/\alpha)=(-1)^{n+1}M_{kln}(\alpha)\,.
\label{eq:moment-parity}
\end{equation}
In Eq.~\eqref{eq:blocks} the coefficients of \(r^0\) and \(r^2\) are indeed even, and those of \(r\) are odd, term by term. This is a main advantage of the functions \(M_{kln}\) over a generic basis of polylogarithms, whose elements have no definite parity.

The parity can also be made manifest in terms of polylogarithms. To this end we use functions whose arguments, \(1-\alpha^2\) and \(1-\alpha^{-2}\), are exchanged by the inversion. For \(\alpha>0\) both arguments are smaller than \(1\), so the polylogarithms are real, and both vanish at \(\alpha=1\). With Nielsen's polylogarithms,
\begin{equation}
S_{n,p}(z)=\frac{(-1)^{n+p-1}}{(n-1)!\,p!}\int_0^1\frac{\dd t}{t}\,\log^{n-1}(t)\,\log^p(1-zt)\,,\qquad \operatorname{Li}_n(z)=S_{n-1,1}(z)\,,
\label{eq:nielsen}
\end{equation}
we define the even and odd combinations
\begin{equation}
\Lambda_n^{\pm}=\operatorname{Li}_n(1-\alpha^2)\pm\operatorname{Li}_n(1-\alpha^{-2})\,,\qquad
\Lambda_{1,3}^{-}=S_{1,3}(1-\alpha^2)-S_{1,3}(1-\alpha^{-2})\,.
\label{eq:lambda-def}
\end{equation}
At weight two, only the odd combination is a new function, since \(\Lambda_2^+=-\frac12L^2\). The functions in Eq.~\eqref{eq:blocks} then require
\begin{align}
M_{100}={}&-\Lambda_2^-\,,\nonumber\\
M_{011}={}&-2\Lambda_3^++\frac12L\Lambda_2^-\,,\nonumber\\
M_{200}={}&-4\Lambda_3^--\frac13L^3\,,\qquad\qquad
M_{020}=\frac1{12}L^3+2\zeta(2)L\,,\nonumber\\
M_{111}={}&-4\Lambda_4^++L\Lambda_3^--\zeta(2)L^2\,,\nonumber\\
M_{120}={}&-2\Lambda_{1,3}^--2L\Lambda_3^++\frac34L^2\Lambda_2^--2\zeta(2)\Lambda_2^-+4\zeta(3)L\,,
\label{eq:moments-symmetric}
\end{align}
in agreement with the parity in Eq.~\eqref{eq:moment-parity}. Substituting these in Eq.~\eqref{eq:blocks} we obtain
\begin{align}
g_1={}&rL\,,\qquad\qquad g_2=L^2-2r\Lambda_2^-\,,\nonumber\\
g_{3,1}={}&6L\Lambda_2^--24\bigl[\Lambda_3^+-\zeta(3)\bigr]-r\bigl[12\Lambda_3^-+L^3+12\zeta(2)L\bigr]\,,\nonumber\\
g_{3,2}={}&-\frac{r}{6}L^3+r^2\bigl[4\Lambda_3^+-L\Lambda_2^-\bigr]\,,\nonumber\\
g_4={}&\frac{L^4}{12}+8\zeta(2)L^2
-r\left[16\Lambda_{1,3}^-+20L\Lambda_3^+-\frac{15}{2}L^2\Lambda_2^-+12\zeta(2)\Lambda_2^--20\zeta(3)L\right]\nonumber\\
&-r^2\left[16\Lambda_4^+-2L\Lambda_3^-+\frac12\bigl(\Lambda_2^-\bigr)^2+\frac{L^4}{24}+2\zeta(2)L^2\right].
\label{eq:blocks-symmetric}
\end{align}
These expressions are real and hold for all \(\alpha>0\), that is, in the Euclidean region. They also show that the functions are regular at the pseudothreshold, \(\alpha=1\), where \(r\) has a pole: \(L\) and all the \(\Lambda\)'s vanish there, so that the odd coefficients of \(r\) vanish linearly in \(L\) and the even coefficients of \(r^2\) quadratically.

\subsection{Generalized polylogarithms and analytic continuation}
\label{sec:em-cusp-continuation}

The functions can also be written in terms of generalized polylogarithms (GPLs) of argument \(x=\alpha^2\), with \(0<x<1\) and
\begin{equation}
r=\frac{1+x}{1-x}\,,\qquad L=\log x\,.
\end{equation}
We abbreviate \(G_{b_1\cdots b_m}=G(b_1,\ldots,b_m;x)\) for \(b_i\in\{0,1\}\), where
\begin{equation}
G(b_1,\ldots,b_m;x)=\int_0^x\frac{\dd z}{z-b_1}\,G(b_2,\ldots,b_m;z)\,,\qquad G(\,;x)=1\,.
\label{eq:gpl-def}
\end{equation}
Using shuffle identities we remove all words ending in \(0\) in favour of explicit powers of \(L\). The words that remain end in \(1\), for example \(G_1=\log(1-x)\) and \(G_{0\cdots01}=-\operatorname{Li}_n(x)\) for a word of length \(n\). The moments are
\begin{align}
M_{100}={}&-2G_{01}+2LG_1-\frac12L^2-2\zeta(2)\,,\nonumber\\
M_{011}={}&-2G_{001}+LG_{01}-\frac1{12}L^3-\zeta(2)L-2\zeta(3)\,,\nonumber\\
M_{200}={}&4G_{001}-8G_{011}-8G_{101}+8LG_{11}-2\bigl[L^2+4\zeta(2)\bigr]G_1+\frac13L^3+4\zeta(2)L-4\zeta(3)\,,\nonumber\\
M_{120}={}&-4G_{0001}+2LG_{001}-\left[\frac12L^2+4\zeta(2)\right]G_{01}+\left[\frac16L^3+4\zeta(2)L\right]G_1
-\frac1{24}L^4-\frac32\zeta(2)L^2+2\zeta(3)L-14\zeta(4)\,,\nonumber\\
M_{111}={}&4\bigl[G_{0001}-G_{0011}-G_{0101}-G_{1001}\bigr]+L\bigl[2G_{011}+2G_{101}-G_{001}\bigr]\nonumber\\
&-\left[\frac16L^3+2\zeta(2)L+4\zeta(3)\right]G_1+\zeta(3)L+3\zeta(4)\,,
\label{eq:moment-gpls}
\end{align}
and \(M_{020}\) is given in Eq.~\eqref{eq:moments-symmetric}. The functions entering the tripole are
\begin{align}
g_1={}&rL\,,\qquad\qquad g_2=L^2-r\bigl[4G_{01}-4LG_1+L^2+4\zeta(2)\bigr]\,,\nonumber\\
g_{3,1}={}&-24G_{001}+12LG_{01}-L^3-12\zeta(2)L\nonumber\\
&+r\Bigl[12G_{001}-24G_{011}-24G_{101}+24LG_{11}-6\bigl(L^2+4\zeta(2)\bigr)G_1+L^3-12\zeta(3)\Bigr]\,,\nonumber\\
g_{3,2}={}&-\frac{r}{6}L^3+r^2\left[4G_{001}-2LG_{01}+\frac16L^3+2\zeta(2)L+4\zeta(3)\right]\,,\nonumber\\
g_4={}&\frac1{12}L^4+8\zeta(2)L^2\nonumber\\
&-r\left[32G_{0001}-12LG_{001}+\bigl(L^2+24\zeta(2)\bigr)G_{01}-\left(\frac13L^3+24\zeta(2)L\right)G_1+\frac14L^4+11\zeta(2)L^2+92\zeta(4)\right]\nonumber\\
&+r^2\biggl[16G_{0001}-24G_{0011}-20G_{0101}-16G_{1001}+2L\bigl(6G_{011}+4G_{101}-G_{001}\bigr)-\bigl(L^2+4\zeta(2)\bigr)G_{01}\nonumber\\
&-\left(\frac23L^3+8\zeta(2)L+16\zeta(3)\right)G_1+\frac16L^4+3\zeta(2)L^2+2\zeta(3)L+7\zeta(4)\biggr]\,.
\label{eq:block-gpls}
\end{align}

\emph{Physical kinematics.} The continuation is needed when partons \(I\) and \(J\) are both incoming or both outgoing. Then \(\alpha_{IJ}=-|\alpha_{IJ}|+i0\) with \(|\alpha_{IJ}|<1\), which is reached from \(\alpha_{IJ}>0\) by rotating \(\alpha_{IJ}\) through an angle \(\pi\) at fixed modulus. Along this path \(x=\alpha_{IJ}^2\) encircles the origin once, counterclockwise, and returns to its initial value. The GPLs in Eqs.~\eqref{eq:moment-gpls} and~\eqref{eq:block-gpls} do not change: a word ending in \(1\) has a convergent Taylor expansion around \(x=0\) for \(|x|<1\), and is therefore single valued on this path. The rational function \(r\) does not change either. The only effect of the continuation is thus on the explicit logarithms,
\begin{equation}
L\;\longrightarrow\;L+2\pi i\,,
\label{eq:winding}
\end{equation}
where on the right-hand side \(L=\log|\alpha_{IJ}|^2\). The threshold for producing the pair is at \(x\to1\) with \(L\to2\pi i\). For the other pairs \(\alpha_{IJ}>0\), and no continuation is needed.

The two representations are complementary. In Eq.~\eqref{eq:block-gpls} the inversion symmetry is hidden, since \(\alpha\to1/\alpha\) takes \(x\) to \(1/x>1\), on the branch cut of the GPLs, and so is the regularity at the pseudothreshold. Equation~\eqref{eq:blocks-symmetric} displays both properties, but it is less convenient for the continuation: when \(x\) encircles the origin, \(1-\alpha^2\) and \(1-\alpha^{-2}\) both encircle the point \(1\), which is the branch point of the polylogarithms. For example, \(\operatorname{Li}_n(1-x)\to\operatorname{Li}_n(1-x)-2\pi i\,\log^{n-1}(1-x)/(n-1)!\).

The ancillary file \texttt{massive\_tripole.wl} evaluates the single-angle functions and the tripole through three loops in terms of classical polylogarithms, including this continuation. It also contains the expressions of the functions in terms of GPLs.

\subsection{Rational prefactors and singularities}
\label{sec:em-powers-of-r}

The relation between the pure functions and the powers of \(r\) that multiply them can be understood from their differentials and from their behaviour at \(\alpha=\pm1\), where \(r\) has poles. Consider first the differentials,
\begin{equation}
\dd M_{100}=-2L\,\dd\log\frac{\alpha}{1-\alpha^2}\,,\qquad
\dd M_{011}=\frac12M_{100}\,\dd L\,,\qquad
\dd M_{200}=-4M_{100}\,\dd\log\frac{\alpha}{1-\alpha^2}\,.
\label{eq:moment-differentials}
\end{equation}
Under inversion \(\dd L\) is odd, while \(\dd\log[\alpha/(1-\alpha^2)]\) is even. With \(\alpha\) and \(\alpha/(1-\alpha^2)\) as letters, the parity of a pure function is therefore determined by the number of entries \(\alpha\) in its symbol. The functions \(M_{011}\) and \(M_{200}\) are both obtained from \(M_{100}\) by one integration, but with different letters. They have opposite parity, and hence in \(g_{3,1}\) and \(g_{3,2}\) they multiply even and odd powers of \(r\), respectively.

Consider next the singularities. At the pseudothreshold, \(\alpha=1\), the poles of \(r\) must cancel. The coefficient of \(r\) is odd and vanishes there automatically, but for the coefficient of \(r^2\), which is even, this is a constraint. At the threshold, \(\alpha\to-1\), the relative velocity of the two partons is \(v=1/r\to0\), see Sec.~\ref{sec:limits}. There the coefficient of \(r\) does not vanish, and gives rise to the Coulomb singularity \(1/v\), up to logarithms of \(v\). A term with \(r^2\) could generate a stronger singularity, \(1/v^2\). This does not occur, since the coefficients of \(r^2\) in Eq.~\eqref{eq:blocks} vanish also for \(\alpha\to-1\), where \(L\to2\pi i\): in \(g_{3,2}\) because \(M_{011}\) vanishes, and in \(g_4\) because \(M_{111}\) and \(M_{020}\) vanish, while the remaining terms cancel each other.

These conditions are restrictive. With the letters above and \(\alpha\) as the first entry, there are only two even functions of weight three, \(M_{011}\) and \(LM_{100}\), besides the constant \(\zeta(3)\). The constant \(\zeta(3)\) is excluded as a coefficient of \(r^2\) by regularity at the pseudothreshold, and \(LM_{100}\) by the absence of a double pole at the threshold. Thus \(M_{011}\) is the only function of weight three that can multiply \(r^2\), as it does in \(g_{3,2}\).

\section{Kinematic limits of the tripole}
\label{sec:em-threshold-limits}

In this section we derive the limits of the tripole presented in Section~\ref{sec:limits}, at production threshold and when one parton becomes massless, and give the explicit coefficients through three loops. The derivations assume the commutator structure of Eq.~\eqref{eq:commutator}, which we have established through three loops only.

\subsection{Production threshold}
\label{sec:em-threshold}

We start from the tripole written out in Eq.~\eqref{TripoleExpand}.
Near the production threshold of partons 1 and 2, both outgoing, the cusp angles become
\begin{align}
    \alpha_{12}=-1+v+{\cal O}\left(v^2\right),\quad 
    \alpha_{23}=\alpha_{13}\left(1+v\cos\left(\theta\right)\right)+{\cal O}\left(v^2\right).
\end{align}
The dipole function, ${\mathcal K}(\alpha_{13})$ (${\mathcal P}(\alpha_{13})$) is the same as ${\mathcal K}(\alpha_{23})$(${\mathcal P}(\alpha_{23})$) up to ${\cal O}\left(v\right)$, while ${\mathcal K}(\alpha_{12})$ and ${\mathcal P}\left(\alpha_{12}\right)$ are parametrized, guided by their explicit form in Eq.~\eqref{eq:dipoles}, by poles in $v$ with logarithms,
\begin{align}
    \begin{split}
        {\mathcal K}\left(\alpha_{12}\right)=&\,\,\frac{i\pi}{v}\sum_{m}{\mathcal K}_{-1,m}\log^m\left(v\right)+{\cal O}\left(v^0\right),\quad
       {\mathcal K}\left(\alpha_{23}\right)= {\mathcal K}\left(\alpha_{13}\right)+\alpha_{13}\cos\left(\theta\right)v\frac{d{\mathcal K}\left(\alpha_{13}\right)}{d\alpha_{13}}+{\cal O}\left(v^2\right),
       \\
       {\mathcal P}\left(\alpha_{12}\right)=&\,\,\frac{i\pi}{v}\sum_{m}{\mathcal P}_{-1,m}\log^m\left(v\right)+{\cal O}\left(v^0\right),\quad
       {\mathcal P}\left(\alpha_{23}\right)= {\mathcal P}\left(\alpha_{13}\right)+\alpha_{13}\cos\left(\theta\right)v\frac{d{\mathcal P}\left(\alpha_{13}\right)}{d\alpha_{13}}+{\cal O}\left(v^2\right).
    \end{split}
\end{align}
The factor $i\pi$ arises from the continuation $\log\alpha_{12}\to\log|\alpha_{12}|+i\pi$ of Sec.~\ref{sec:em-cusp-continuation}. Because of the antisymmetry under \(1\leftrightarrow2\), the poles in $v$ cancel, leaving logarithmic divergences in Eq.~\eqref{TripoleExpand},
\begin{align}
     {\cal T}_{123}\bigg|_{v\to 0}=\frac{i\pi}{2}\cos\left(\theta\right)\sum_{m}\log^m\left(v\right){\cal C}_{m}\left(\alpha_{13}\right)=\frac{i\pi}{2}\cos\left(\theta\right)\sum_{m}\log^m\left(v\right)\bigg[{\mathcal P}_{-1,m}\frac{d{\mathcal K}\left(\alpha_{13}\right)}{d\log\alpha_{13}}-{\mathcal K}_{-1,m}\frac{d{\mathcal P}\left(\alpha_{13}\right)}{d\log\alpha_{13}}\bigg].
\end{align}
Through ${\cal O}(a^2)$, the pole of ${\mathcal K}(\alpha_{12})$ has no logarithms, ${\mathcal K}_{-1,m}=0$ for $m\geq1$, while that of ${\mathcal P}(\alpha_{12})$ has at most one, ${\mathcal P}_{-1,m}=0$ for $m\geq2$, since the double logarithms $\log^2(v)/v$ in $g_{3,1}$ and $g_4$ cancel in ${\mathcal P}^{(2)}(\alpha_{12})$. The coefficients with $m=0$ contribute to ${\cal T}_{123}$ only at ${\cal O}(v^0)$. We therefore focus on ${\mathcal P}_{-1,1}$, which governs the leading behaviour for $v\to0$. Up to three loops this is a single logarithm in $v$, which involves only the derivative of ${\mathcal K}(\alpha_{13})$,
\begin{align}
     {\cal T}_{123}\bigg|_{v\to 0}=\frac{i\pi}{2}\cos\left(\theta\right)\log\left(v\right)\bigg[a^2{\cal C}_{1}^{(2)}+a^3{\cal C}_{1}^{(3)}\bigg]+{\cal O}\left(a^4\right)+{\cal O}\left(v^0\right),
\end{align}
where the coefficients ${\cal C}_{1}^{(n)}$ are given by
\begin{align}
    {\cal C}_{1}^{(2)}={\mathcal P}_{-1,1}^{(1)}\frac{d{\mathcal K}^{(1)}\left(\alpha_{13}\right)}{d\log\alpha_{13}},\quad {\cal C}_{1}^{(3)}={\mathcal P}_{-1,1}^{(1)}\frac{d{\mathcal K}^{(2)}\left(\alpha_{13}\right)}{d\log\alpha_{13}}+{\mathcal P}_{-1,1}^{(2)}\frac{d{\mathcal K}^{(1)}\left(\alpha_{13}\right)}{d\log\alpha_{13}}.
\end{align}
The cusp contributions, ${\mathcal K}^{(1)}$ and ${\mathcal K}^{(2)}$ are provided in Eq.~\eqref{eq:dipoles}, while ${\mathcal P}_{-1,1}^{(1)}$ and ${\mathcal P}_{-1,1}^{(2)}$ can be obtained by taking the limit of Eq.~\eqref{eq:dipoles},
\begin{align}
    {\mathcal P}_{-1,1}^{(1)}=8,\quad {\mathcal P}_{-1,1}^{(2)}=8\left(\kappa-4C_A\right).
    \end{align}
The pole of ${\mathcal K}(\alpha_{12})$ has the coefficients ${\mathcal K}_{-1,0}^{(1)}=-4$ and ${\mathcal K}_{-1,0}^{(2)}=-4\left(\kappa-4C_A\right)$. Hence ${\mathcal P}_{-1,1}=-2\,{\mathcal K}_{-1,0}$ through ${\cal O}(a^2)$. With $k={\mathcal K}_{-1,0}$, this gives Eqs.~\eqref{threshold_parametrization} and~\eqref{eq:threshold-logs}, where only the cusp anomalous dimension appears.
The coefficient ${\cal C}_{1}$ is presented below for up to three loops,
\begin{subequations}
\begin{align}
\begin{split}
  {\cal C}_{1}^{(2)}=&\,\, 32 \left[-r\left(\alpha_{13}\right)+\frac{1}{2}\left(1-r^2\left(\alpha_{13}\right)\right)M_{000}\left(\alpha_{13}\right)\right],
\end{split}
\\
\begin{split}
    {\cal C}_{1}^{(3)}=&\,\,32\bigg\{c\left[-r\left(\alpha_{13}\right)+\frac{1}{2}\left(1-r^2\left(\alpha_{13}\right)\right)M_{000}\left(\alpha_{13}\right)\right]
    \\&\,\,+C_A\bigg[\left(1-r^2\left(\alpha_{13}\right)\right)\left(M_{000}\left(\alpha_{13}\right)-M_{020}\left(\alpha_{13}\right)\right)+\left(2r^2\left(\alpha_{13}\right)-1\right)M_{100}\left(\alpha_{13}\right)
    \\&\,\,+r\left(\alpha_{13}\right)\left(2+4\zeta(2)+\frac{1}{2}M_{000}^2\left(\alpha_{13}\right)\right)+2r\left(\alpha_{13}\right)\left(r^2\left(\alpha_{13}\right)-1\right)M_{011}\left(\alpha_{13}\right)\bigg]\bigg\}.
    \end{split}
\end{align}
\end{subequations}
These expressions hold for $\alpha_{13}>0$, with parton 3 incoming. If it is outgoing, they should be continued as in Sec.~\ref{sec:em-cusp-continuation}.

\subsection{One-massless limit}
\label{sec:em-lightlike-source}

In this section, we analyze the one-massless limit, where $\beta_3^2\sim \lambda^2$ while $\beta_1$ and $\beta_2$ remain timelike. According to Eq.~\eqref{eq:kinematics}, $\alpha_{13}$ and $\alpha_{23}$ vanish linearly in $\lambda$, while $\alpha_{12}$ remains finite. We parametrize them by
\begin{equation}
\label{OneMasslessPara}
   \alpha_{13}=\frac{\lambda}{\sqrt{y_{123}}}\,,\qquad
    \alpha_{23}=\lambda\sqrt{y_{123}}\,,\qquad y_{123}=\frac{\alpha_{23}}{\alpha_{13}}\simeq \frac{\beta_1\cdot \beta_3\sqrt{\beta_2^2}}{\beta_2\cdot\beta_3\sqrt{\beta_1^2}}\,,
\end{equation}
where the ratio $y_{123}$ is fixed in the limit. This is the variable $y_{IJk}$ introduced below Eq.~\eqref{eq:kinematics}, written in terms of the velocities. Collecting the dipole functions with argument $\alpha_{12}$, we rewrite Eq.~\eqref{TripoleExpand} as
\begin{align}
\label{OneMasslessRewrite}
    \begin{split}
         {\cal T}_{123}=&\,\,\frac{1}{2} {\mathcal K}(\alpha_{12})\left[{\mathcal P}(\alpha_{13})-{\mathcal P}(\alpha_{23})\right]+\frac{1}{2} {\mathcal P}(\alpha_{12})\left[{\mathcal K}(\alpha_{23})-{\mathcal K}(\alpha_{13})\right]
         \\&\,\,+\frac{1}{2} \left[{\mathcal K}(\alpha_{13}){\mathcal P}(\alpha_{23})-{\mathcal K}(\alpha_{23}){\mathcal P}(\alpha_{13})\right].
    \end{split}
\end{align}
In this limit ${\mathcal K}(\alpha_{12})$ and ${\mathcal P}(\alpha_{12})$ do not change, while all other dipole functions are evaluated at small $\alpha$. The former are independent functions of $\alpha_{12}$, so the coefficient of each must have a finite limit. We allow for a general singular behaviour of ${\mathcal P}$ at small $\alpha$,
\begin{equation}
 {\mathcal P}(\alpha)\big|_{\alpha\to0}=\sum_{m,n\geq0}{\mathcal P}_{m,n}\,\alpha^{-m}\log^n(\alpha)+{\cal O}\left(\alpha\right).
 \label{OneMasslessPSing}
\end{equation}
We first argue that $m$ should be zero, otherwise the first term on the right-hand side of Eq.~\eqref{OneMasslessRewrite} diverges as $\lambda^{-m}$ in this limit. Second, consider the following difference appearing in ${\mathcal P}(\alpha_{13})-{\mathcal P}(\alpha_{23})$,
\begin{equation}
 \log^n(\alpha_{13})-\log^n(\alpha_{23})=-n\log(y_{123})\log^{n-1}(\lambda)+\mathcal O\bigl(\log^{n-3}(\lambda)\bigr),
\end{equation}
where the leading order, $\log^{n}\left(\lambda\right)$, in each term cancels, leaving $\log^{n-1}\left(\lambda\right)$ divergence. The smooth-limit constraint then requires that only ${\mathcal P}_{0,0}$ and ${\mathcal P}_{0,1}$ can be nonzero,
\begin{equation}
 {\mathcal P}(\alpha)\big|_{\alpha\to0}={\mathcal P}_{\ell}\log(\alpha)+{\mathcal P}_{0}+{\cal O}\left(\alpha\right),
 \label{OneMasslessPSing2}
\end{equation}
where we used simplified notation ${\mathcal P}_{\ell}$ and ${\mathcal P}_{0}$ replacing ${\mathcal P}_{0,1}$ and ${\mathcal P}_{0,0}$ respectively. The asymptotic behaviour of ${\mathcal K}(\alpha)$ is presented in Eq.~\eqref{OneMasslessKAsym}. The logarithm was established in Ref.~\cite{Korchemsky:1987wg}. A constant ${\mathcal K}_0$ would contribute $-{\mathcal K}_0\,\mathbf T_3\cdot\sum_{I\neq3}\mathbf T_I$ to Eq.~\eqref{eq:soft-anomalous-dimension} as parton 3 becomes lightlike, where the sum runs over the other massive partons. When massless partons are also present, this is a colour correlation. The small-mass limit, however, differs from the massless case only by one-parton factors~\cite{Mitov:2006xs,Becher:2007cu}, and hence ${\mathcal K}_0=0$. We verified this through three loops: the constant term of $\Gamma_{\rm cusp}^{(R)}$~\cite{Grozin:2015kna} at $\alpha\to0$ equals $2\Omega_R$, with $\Omega_R$ determined independently from the heavy-to-light soft function~\cite{Bruser:2019yjk}.

Using Eqs.~\eqref{OneMasslessKAsym} and~\eqref{OneMasslessPSing2}, the first two terms in Eq.~\eqref{OneMasslessRewrite} give $-\frac12{\mathcal P}_\ell\,{\mathcal K}(\alpha_{12})\log(y_{123})$ and $-\frac12\gamma_{\text{cusp}}{\mathcal P}(\alpha_{12})\log(y_{123})$, respectively. In the last term the products of two logarithms cancel, leaving $\frac12\gamma_{\text{cusp}}{\mathcal P}_0\log(y_{123})$. The one-massless limit of the tripole contribution is therefore
\begin{align}
\Trp\big|_{\lambda\to 0}=&\,\,-\frac12\log\left(y_{123}\right)\,
\bigl\{\gamma_{\text{cusp}}[{\mathcal P}(\alpha_{12})-{\mathcal P}_0]+{\mathcal P}_\ell\,{\mathcal K}(\alpha_{12})\bigr\}+{\cal O}\left(\lambda\right)\equiv \log\left(y_{123}\right){\cal R}\left(\alpha_{12}\right)+{\cal O}\left(\lambda\right).
\label{OneMasslessR}
\end{align}
Notice that this one-massless limit is proportional to a single logarithm in $y_{123}$. Its coefficient defines a function ${\cal R}(\alpha)$ of a single angle.

We now return to three massive partons with general angles, and use ${\cal R}$, evaluated at each of the three angles, to eliminate ${\mathcal P}$ from Eq.~\eqref{eq:commutator}. Since $\Alt[{\mathcal K},{\mathcal K}]=0$ and constants drop out of $\Alt$, one has $\Alt[{\cal R},{\mathcal K}]=-\frac12\gamma_{\text{cusp}}\Alt[{\mathcal P},{\mathcal K}]=\gamma_{\text{cusp}}\Trp$, which is Eq.~\eqref{eq:reconstruction}. This is consistent with the one-massless limit: Eqs.~\eqref{OneMasslessKAsym} and~\eqref{OneMasslessPSing2} imply that ${\cal R}(\alpha)$ vanishes for $\alpha\to0$, so only the terms with ${\cal R}(\alpha_{12})$ survive in $\Alt[{\cal R},{\mathcal K}]$ when parton 3 becomes lightlike.

For massive partons $I,J$ and a massless parton $k$, the coefficient of $\mathbf T_{(IJk)}$ in Eq.~\eqref{eq:soft-anomalous-dimension} is $\mathcal T_{IJk}={\cal R}(\alpha_{IJ})\log(y_{IJk})$, where $\log(y_{IJk})=\log[\mu m_J/(-s_{kJ})]-\log[\mu m_I/(-s_{kI})]$ with the prescription of Eq.~\eqref{eq:soft-anomalous-dimension}.

Since $\gamma_{\text{cusp}}$, ${\mathcal K}$ and ${\mathcal P}$ all start at order $a$, the expansion of ${\cal R}$ starts at order $a^2$, ${\cal R}=a^2{\cal R}^{(2)}+a^3{\cal R}^{(3)}+{\cal O}(a^4)$. Writing $\gamma_{\text{cusp}}=\sum_{n\geq1}a^n\gamma_{\text{cusp}}^{(n)}$, and similarly for ${\mathcal P}_\ell$ and ${\mathcal P}_0$, the definition in Eq.~\eqref{OneMasslessR} gives
\begin{align}
\begin{split}
{\cal R}^{(2)}={}&-\tfrac12\bigl\{\gamma_{\text{cusp}}^{(1)}\bigl[{\mathcal P}^{(1)}-{\mathcal P}_0^{(1)}\bigr]+{\mathcal P}_\ell^{(1)}{\mathcal K}^{(1)}\bigr\},\\
{\cal R}^{(3)}={}&-\tfrac12\bigl\{\gamma_{\text{cusp}}^{(1)}\bigl[{\mathcal P}^{(2)}-{\mathcal P}_0^{(2)}\bigr]+\gamma_{\text{cusp}}^{(2)}\bigl[{\mathcal P}^{(1)}-{\mathcal P}_0^{(1)}\bigr]+{\mathcal P}_\ell^{(1)}{\mathcal K}^{(2)}+{\mathcal P}_\ell^{(2)}{\mathcal K}^{(1)}\bigr\},
\end{split}
\label{eq:R-expansion}
\end{align}
where the limit $\alpha\to0$ of Eq.~\eqref{eq:dipoles} yields
\begin{align}
\begin{split}
&\gamma_{\text{cusp}}^{(1)}=4,\qquad {\mathcal P}_\ell^{(1)}=0,\qquad {\mathcal P}_0^{(1)}=-4\zeta(2),\\
&\gamma_{\text{cusp}}^{(2)}=4\kappa-8\zeta(2)C_A,\qquad {\mathcal P}_\ell^{(2)}=4C_A\bigl[6\zeta(2)-\zeta(3)\bigr],\qquad
{\mathcal P}_0^{(2)}=-4\zeta(2)\kappa+C_A\bigl[8\zeta(2)+12\zeta(3)+45\zeta(4)\bigr].
\end{split}
\end{align}
Adding to ${\mathcal P}$ a multiple of ${\mathcal K}$ or a constant changes neither the tripole nor ${\cal R}$. Inserting Eq.~\eqref{eq:dipoles}, we obtain
\begin{align}
\begin{split}
{\cal R}^{(2)}={}&-2\bigl[g_2+4\zeta(2)\bigr],\\
{\cal R}^{(3)}={}&c\,{\cal R}^{(2)}+2C_A\bigl[g_4+g_{3,1}-2\zeta(2)g_2+2\bigl(6\zeta(2)-\zeta(3)\bigr)g_1+12\zeta(3)+65\zeta(4)\bigr],
\end{split}
\label{eq:R-explicit}
\end{align}
with $c$ defined below Eq.~\eqref{eq:tripole} and the functions $g_i(\alpha_{IJ})$ given explicitly in Sec.~\ref{sec:em-one-cusp}. When $I$ and $J$ are both outgoing or both incoming, these functions are continued according to Eq.~\eqref{eq:winding}.

For \(2\to2\) top-pair production, let \(q=-p_k\) be the incoming parton momentum. The Mandelstam variables and the centre-of-mass velocity are defined by 
\begin{equation}
\hat s\equiv (p_I+p_J)^2,\quad \hat t\equiv(q-p_I)^2,\quad \hat u\equiv(q-p_J)^2,\quad m_t^2\equiv p_I^2=p_J^2,\quad v_{\rm cm}\equiv\sqrt{1-\frac{4m_t^2}{\hat s}}.
\end{equation}
The rescaling invariant variables are then written in terms of these kinematic variables,
\begin{align}
\alpha_{IJ}=-\frac{1-v_{\rm cm}}{1+v_{\rm cm}},\qquad
 y_{IJk}=\frac{m_t^2-\hat t}{m_t^2-\hat u}.
\end{align}
For the other incoming parton $\log(y_{IJk})$ changes sign.

\end{document}